\documentclass[letterpaper,twocolumn,10pt]{article}
\usepackage{usenix-squeeze}
\usepackage{amsmath}

\newcommand{\SystemAbbr}{Crumple}
\newcommand{\SystemFullName}{\SystemAbbr}
\newcommand{\SystemAlias}{}

\usepackage{tikz}       %
\usetikzlibrary{positioning, arrows.meta, shapes.geometric, calc}
\usepackage{bytefield}  %
\usepackage{booktabs}   %
\usepackage{array}      %
\usepackage{subcaption} %
\usepackage{graphicx}   %
\usepackage{listings}   %
\usepackage{xcolor}     %
\usepackage{xspace}     %
\usepackage{algorithm}  %
\usepackage[noend]{algpseudocode}
\usepackage{placeins}   %
\usepackage{float}      %
\usepackage{dblfloatfix} %
\usepackage[normalem]{ulem} %
\usepackage{soul} %
\soulregister\cite7
\soulregister\parencite7
\soulregister\textcite7
\soulregister\autocite7
\usepackage{enumitem} %

\usepackage[capitalise,noabbrev]{cleveref}

\setlist[itemize,enumerate]{topsep=2pt,noitemsep,leftmargin=*}
\AtBeginDocument{%
    \setlength{\abovedisplayskip}{3pt plus 1pt minus 1pt}%
    \setlength{\belowdisplayskip}{3pt plus 1pt minus 1pt}%
    \setlength{\abovedisplayshortskip}{2pt plus 1pt minus 1pt}%
    \setlength{\belowdisplayshortskip}{2pt plus 1pt minus 1pt}%
}

\newcommand{\BaselineFragTHPMappedCovRange}{9.7\%--24.5\%}
\newcommand{\BaselineLeafPageFracMin}{99.4\%}
\newcommand{\BaselinePteLatencyFracAvg}{86.3\%}
\newcommand{\BaselinePteLatencyFracMax}{92.7\%}
\newcommand{\BaselinePteLatencyFracMin}{82.1\%}
\newcommand{\BaselineScalingPteLatencyFracAvg}{87.0\%}
\newcommand{\BaselineScalingXsbenchPteMemNormAtOneG}{0.01}
\newcommand{\BaselineScalingXsbenchPteMemNormAtOneTwentyEightG}{0.29}
\newcommand{\BaselineTHPBtreeHugeWalkFrac}{74.5\%}
\newcommand{\BaselineTHPExBtreeHugeWalkFracMin}{95.0\%}
\newcommand{\BaselineTHPLeafPWCHitRateAvg}{28.5\%}
\newcommand{\BaselineUpperLatencyFracMax}{2.7\%}
\newcommand{\DMTExecutionSpeedupGeoMean}{1.05$\times$}
\newcommand{\DMTLTwoStartExecutionSpeedupGeoMean}{1.07$\times$}
\newcommand{\ECPTExecutionSpeedupGeoMean}{0.97$\times$}
\newcommand{\ECPTLTwoStartExecutionSpeedupGeoMean}{1.07$\times$}
\newcommand{\ECPTLTwoStartWalkSpeedupGeoMean}{1.18$\times$}
\newcommand{\FPTExecutionSpeedupGeoMean}{1.04$\times$}
\newcommand{\FPTLTwoStartExecutionSpeedupGeoMean}{1.06$\times$}
\newcommand{\TPAllocFourKAtPeakRatioPCP}{1.06$\times$}
\newcommand{\TPAllocFourKAtThirtyTwoRatioPCP}{0.97$\times$}
\newcommand{\TPAllocFourKOneWorkerOverheadPCP}{12.0\%}
\newcommand{\TPAllocFourKPeakMPages}{1.43M}
\newcommand{\TPAllocFourKPeakWorkers}{16}
\newcommand{\TPAllocFourKScalingPeak}{8.1$\times$}
\newcommand{\TPAllocTHPOneWorkerGiBs}{5.0\,GiB/s}
\newcommand{\TPAllocTHPPeakGiBs}{17.3\,GiB/s}
\newcommand{\TPAllocTHPPeakWorkers}{16}
\newcommand{\TPAllocTHPScalingPeak}{3.5$\times$}
\newcommand{\TPExecutionSpeedupGeoMean}{1.17$\times$}
\newcommand{\TPExecutionSpeedupLinuxGeoMean}{1.14$\times$}
\newcommand{\TPExecutionSpeedupRange}{1.02$\times$--1.57$\times$}
\newcommand{\TPFBExecutionSpeedupLinuxGeoMean}{0.98$\times$}
\newcommand{\TPFBFallbackWalkFracRange}{76.7\%--100.0\%}
\newcommand{\TPFBWalkSpeedupLinuxGeoMean}{0.86$\times$}
\newcommand{\TPFallbackWalkFracUpper}{0.01\%}
\newcommand{\TPForkInstructionRatioRegularGeoMean}{1.27$\times$}
\newcommand{\TPForkInstructionRatioTHPAtSixteenGiB}{0.95$\times$}
\newcommand{\TPFragTHPExecutionSpeedupGeoMean}{1.07$\times$}
\newcommand{\TPFragTHPExecutionSpeedupRange}{1.01$\times$--1.23$\times$}
\newcommand{\TPFragTHPMappedCovAbsDiffRange}{0.0--0.4\,pp}
\newcommand{\TPFragTHPMappedCovRange}{9.8\%--24.8\%}
\newcommand{\TPFragTHPPrimaryWalkMin}{99.4\%}
\newcommand{\TPFragTHPXsbenchExecutionSpeedup}{1.03$\times$}
\newcommand{\TPFragTHPXsbenchWalkReduction}{90\%}
\newcommand{\TPFragTHPXsbenchWalkSpeedup}{0.19$\times$}
\newcommand{\TPLFAboveEightGain}{4\,pp}
\newcommand{\TPLFEightUtilRange}{96--98\%}
\newcommand{\TPLFSixMinUtil}{84\%}
\newcommand{\TPLTwoStartExecutionSpeedupGeoMean}{1.16$\times$}
\newcommand{\TPLTwoStartWalkSpeedupGeoMean}{1.49$\times$}
\newcommand{\TPMPUserShareMaxDiff}{0.10\%}
\newcommand{\TPMaxFreq}{4\,GHz}
\newcommand{\TPMemTotalSavingsAvg}{59.2\%}
\newcommand{\TPMemTotalSavingsRange}{50.8--63.3\%}
\newcommand{\TPMixedChurnMaxOps}{100}
\newcommand{\TPMixedChurnMaxPageReps}{104M}
\newcommand{\TPMixedChurnMinPageReps}{10.4K}
\newcommand{\TPMixedChurnPoolMiB}{4,064\,MiB}
\newcommand{\TPMixedChurnPoolSlots}{1,040,384}
\newcommand{\TPMixedChurnTHPSuccessFiftyAtHundred}{100.0\%}
\newcommand{\TPMixedChurnTHPSuccessFiftyAtOne}{100.0\%}
\newcommand{\TPMixedChurnTHPSuccessFiftyAtPointZeroOne}{100.0\%}
\newcommand{\TPMixedChurnTHPSuccessFiftyAtTen}{100.0\%}
\newcommand{\TPMixedChurnTHPSuccessNinetyAtHundred}{99.98\%}
\newcommand{\TPMixedChurnTHPSuccessNinetyAtOne}{100.0\%}
\newcommand{\TPMixedChurnTHPSuccessNinetyAtPointZeroOne}{100.0\%}
\newcommand{\TPMixedChurnTHPSuccessNinetyAtTen}{99.98\%}
\newcommand{\TPMixedChurnTHPSuccessNinetyFiveAtHundred}{53.1\%}
\newcommand{\TPMixedChurnTHPSuccessNinetyFiveAtOne}{87.0\%}
\newcommand{\TPMixedChurnTHPSuccessNinetyFiveAtPointZeroOne}{100.0\%}
\newcommand{\TPMixedChurnTHPSuccessNinetyFiveAtTen}{66.2\%}
\newcommand{\TPMixedChurnTHPSuccessSeventyFiveAtHundred}{100.0\%}
\newcommand{\TPMixedChurnTHPSuccessSeventyFiveAtOne}{100.0\%}
\newcommand{\TPMixedChurnTHPSuccessSeventyFiveAtPointZeroOne}{100.0\%}
\newcommand{\TPMixedChurnTHPSuccessSeventyFiveAtTen}{100.0\%}
\newcommand{\TPPdeHitRateImprovAvg}{17.9\,pp}
\newcommand{\TPPdpteHitRateImprovAvg}{15.7\,pp}
\newcommand{\TPPdpteHitRateImprovCanneal}{57.6\,pp}
\newcommand{\TPPdpteHitRateImprovGups}{74.9\,pp}
\newcommand{\TPPostcomputeFastestArea}{9.91\,kGE}
\newcommand{\TPPostcomputeFastestLatency}{242.6\,ps}
\newcommand{\TPPostcomputeFastestSlack}{7.4\,ps}
\newcommand{\TPPrecomputeFastestArea}{50.72\,kGE}
\newcommand{\TPPrecomputeFastestLatency}{325.0\,ps}
\newcommand{\TPPrimaryTableAccessRatioMed}{99.98\%}
\newcommand{\TPPrimaryTableAccessRatioMin}{99.25\%}
\newcommand{\TPPrimaryTableAccessRatioMinWorkload}{TC}
\newcommand{\TinyPteLevelSavingsAvg}{37.1\%}
\newcommand{\TinyPteLevelSpeedupAvg}{1.61$\times$}
\newcommand{\TPScalingGupsPteMemNormRatioAtOneTwentyEightG}{87\%}
\newcommand{\TPScalingGupsPteMemNormRatioAtSixteenG}{29\%}
\newcommand{\TPScalingWalkSpeedupGupsAtOneTwentyEightG}{1.21$\times$}
\newcommand{\TPScalingWalkSpeedupGupsPeak}{2.07$\times$}
\newcommand{\TPScalingWalkSpeedupGupsPeakSize}{8 GiB}
\newcommand{\TPScalingWalkSpeedupXsbenchAtOneG}{1.39$\times$}
\newcommand{\TPScalingWalkSpeedupXsbenchAtOneTwentyEightG}{1.80$\times$}
\newcommand{\TPScalingXsbenchPteMemNormAtOneG}{0.01}
\newcommand{\TPScalingXsbenchPteMemNormAtOneTwentyEightG}{0.05}
\newcommand{\TPTHPExecutionSpeedupGeoMean}{1.06$\times$}
\newcommand{\TPTHPWalkCountRatioGeoMean}{50\%}
\newcommand{\TPTHPWalkSpeedupGeoMean}{1.93$\times$}
\newcommand{\TPTHPXsbenchWalkCountRatio}{10\%}
\newcommand{\TPTwoCycleExecutionSpeedupGeoMean}{1.15$\times$}
\newcommand{\TPTwoCycleExecutionSpeedupLinuxGeoMean}{1.12$\times$}
\newcommand{\TPTwoCycleTHPExecutionSpeedupGeoMean}{1.06$\times$}
\newcommand{\TPTwoCycleTHPWalkSpeedupGeoMean}{1.76$\times$}
\newcommand{\TPTwoCycleWalkSpeedupGeoMean}{1.47$\times$}
\newcommand{\TPTwoCycleWalkSpeedupLinuxGeoMean}{1.47$\times$}
\newcommand{\TPTwoMBFragTHPWalkSpeedupGeoMean}{1.32$\times$}
\newcommand{\TPTwoMBFragTHPWalkSpeedupRange}{1.21$\times$--1.39$\times$}
\newcommand{\TPTwoMBTHPExecutionSpeedupGeoMean}{1.06$\times$}
\newcommand{\TPTwoMBTHPLeafPWCHitRateAvg}{98.4\%}
\newcommand{\TPTwoMBTHPLeafPWCHitRateImprovAvg}{69.9\,pp}
\newcommand{\TPTwoMBTHPWalkCountRatioGeoMean}{100\%}
\newcommand{\TPTwoMBTHPWalkSpeedupGeoMean}{2.64$\times$}
\newcommand{\TPTwoMBTHPXsbenchWalkSpeedup}{2.34$\times$}
\newcommand{\TPTwoMBTwoCycleTHPExecutionSpeedupGeoMean}{1.05$\times$}
\newcommand{\TPTwoMBTwoCycleTHPWalkSpeedupGeoMean}{2.35$\times$}
\newcommand{\TPUserSpaceMemSaving}{74.8\%}
\newcommand{\TPWalkSpeedupGeoMean}{1.58$\times$}
\newcommand{\TPWalkSpeedupHighRange}{1.77$\times$--1.98$\times$}
\newcommand{\TPWalkSpeedupLinuxGeoMean}{1.56$\times$}
\newcommand{\TPWalkSpeedupRange}{1.41$\times$--1.98$\times$}
\newcommand{\TPXsbenchPteFastIncrease}{117.6\%}
\newcommand{\TPXsbenchPteSlowReduction}{60.6\%}
\newcommand{\VanillaNoPCPAllocFourKAtPeakMPages}{0.52M}
\newcommand{\VanillaPCPAllocTHPAtPeakGiBs}{46.2\,GiB/s}
\newcommand{\VanillaPCPOverTPAllocTHPAtPeakRatio}{2.7$\times$}
\newcommand{\sysname}[1]{\textsc{#1}}  %

\newcommand{\DMT}{\sysname{DMT}\xspace}           %
\newcommand{\ECPT}{\sysname{ECPT}\xspace}         %
\newcommand{\FPT}{\sysname{FPT}\xspace} %
\newcommand{\DMTeval}{\sysname{DMT$^*$}\xspace}           %
\newcommand{\TP}{\sysname{TP}\xspace}             %

\newcommand{\TPFB}{\sysname{\SystemAbbr-FB}\xspace}        %
\newcommand{\TPTwoMB}{\sysname{\SystemAbbr-2MB-TLB}\xspace} %
\newcommand{\PaperSystem}{\sysname{\SystemAbbr}\xspace}
\newcommand{\QEMU}{\sysname{QEMU}\xspace}          %
\newcommand{\EMT}{\sysname{EMT}\xspace}            %

\newcommand{\TLB}{\sysname{TLB}\xspace}           %
\newcommand{\PWC}{\sysname{PWC}\xspace}           %

\newcommand{\LUT}{\sysname{LUT}\xspace}           %

\newcommand{\TinyPTE}{TP PTE\xspace} %
\newcommand{\TinyPTEs}{TP PTEs\xspace} %

\newcommand{\PID}{\textrm{PID}}

\newcommand{\concat}{\mathbin{\|}}
\newcommand{\VA}{\textrm{VA}}
    \makeatletter
    \@ifclassloaded{acmart}{}{%
      \renewcommand{\section}{%
        \@startsection{section}{1}{\z@}%
          {-1.2ex \@plus -0.3ex \@minus -0.2ex}%
          {0.45ex \@plus 0.1ex}%
          {\reset@font\large\bf}}%
    }
    \newcommand{\mypara}{%
      \@startsection{paragraph}{4}{\z@}%
        {0.2\baselineskip \@plus 1pt \@minus .2pt}%
        {-1em}%
        {\normalfont\normalsize\bfseries}}
    \makeatother
\newcommand{\defn}[1]{\textbf{\textit{#1}}}

\begin{document}
\date{}
\title{\SystemFullName: Compact Radix Page Tables for Fast Address Translation}
\author{%
    \noalign{\vskip 0.5em}
    \normalfont
    Yuqi Mai\textsuperscript{1}\quad
    Xilin Tang\textsuperscript{1}\quad
    Simon Bertron\textsuperscript{1}\quad
    Linfeng He\textsuperscript{2}\\[0.15em]
    \normalfont
    Martin Farach-Colton\textsuperscript{3}\quad
    Sudarsun Kannan\textsuperscript{2}\quad
    Bill Kuszmaul\textsuperscript{4}\quad
    Alex Conway\textsuperscript{1}\\[0.4em]
    \normalsize\itshape
    \textsuperscript{1}Cornell University\quad
    \textsuperscript{2}Rutgers University\quad
    \textsuperscript{3}New York University\quad
    \textsuperscript{4}Carnegie Mellon University\\
    \noalign{\vskip 0.5em}
}
\maketitle
\pagestyle{plain}

\begin{abstract}
    
Virtual memory translation is a critical component of modern systems but incurs significant overhead due to TLB misses and multi-level page-table walks. 
As memory capacities scale to terabytes and beyond, these overheads increasingly impact execution time. 
While prior work has focused on reducing page-table walk depth, we observe that latency is frequently dominated by fetching leaf-level page table entries (PTEs), which are numerous, poorly cached, and frequently accessed.

We present \SystemFullName\SystemAlias, a hardware-software co-designed page table architecture that reduces translation overhead by compressing PTEs rather than shortening walk depth.
\PaperSystem replaces conventional page frame numbers with compact encodings using tiny-pointer allocation, reducing PTE size by 4$\times$, which significantly improves both Page Walk Cache (PWC) utilization and data cache locality across all page-table levels, including the leaf level.
\PaperSystem preserves standard radix-tree walk semantics while introducing mechanisms for efficient decoding, huge-page support and multi-process sharing.

We implement \PaperSystem in Linux and evaluate it using full-system simulation.
Across diverse memory-intensive workloads, \PaperSystem achieves geometric mean page-walk and execution speedups of \TPWalkSpeedupGeoMean~and \TPExecutionSpeedupGeoMean, respectively, while reducing user-space page table memory footprint by \TPUserSpaceMemSaving.
Our results demonstrate that compressing page table entries is an effective and complementary approach to accelerating address translation in modern systems.
\end{abstract}

\section{Introduction}
\label{sec:intro}

Virtual memory translation lies on the critical path of every memory access, and it is becoming increasingly expensive~\cite{DBLP:conf/IEEEpact/BhattacharjeeM09,DBLP:conf/isca/KarakostasGACHM15,DBLP:conf/micro/KanellopoulosNB23,DBLP:conf/iiswc/LindsayB24,DBLP:conf/asplos/KanellopoulosSB25}.
TLBs hold only a few thousand entries~\cite{DBLP:conf/asplos/GosakanHKMMSTWB23,DBLP:conf/asplos/0001VSB22}, while server DRAM now scales to terabytes~\cite{GoogleMemOptMachines,AWSHighMemory}, leaving an ever-larger fraction of workloads beyond TLB reach.
Frequent TLB misses trigger expensive page-table walks, an overhead that consumes 20--50\% of execution time in memory-intensive workloads~\cite{DBLP:conf/isca/BarrCR10,DBLP:conf/isca/BarrCR11,DBLP:conf/micro/Bhattacharjee13,DBLP:conf/asplos/Bhattacharjee17,DBLP:conf/hpca/BhattacharjeeLM11,DBLP:conf/asplos/BhattacharjeeM10,DBLP:conf/isca/GandhiHS16}.
Emerging disaggregated memory systems based on CXL further widen this gap: they expand memory capacity by orders of magnitude, often with higher access latency and deeper memory hierarchies~\cite{DBLP:conf/micro/SunYYKSHJALJ0AX23,DBLP:conf/usenix/GaoKTCSJ24}.

Modern memory-management systems organize the page table as a multi-level radix tree~\cite{AmdManual2026,IntelManual2025,fourlevel2005LWN,fivelevel2017LWN}.
On a TLB miss, the hardware page-table walker must traverse these levels sequentially, following a chain of pointers.
Because each memory access depends on the result of the previous one, radix translation is inherently serialized.
On standard x86-64 systems, a walk traverses four levels, and
some modern server processors have even introduced 5-level paging architectures~\cite{fivelevel2017LWN,Intel5Level2017,SunnyCove2019}.
As a result, much prior work has tried to cut page-table-walk cost by reducing walk depth~\cite{DBLP:conf/asplos/SkarlatosKXT20,DBLP:conf/asplos/0001VSB22,MLTrans2018NIPS,DBLP:conf/micro/0002CXSHVA025,DBLP:conf/asplos/00030CLKX24}.

\begin{figure}[!htpb]
    \centering
    \includegraphics[width=\columnwidth]{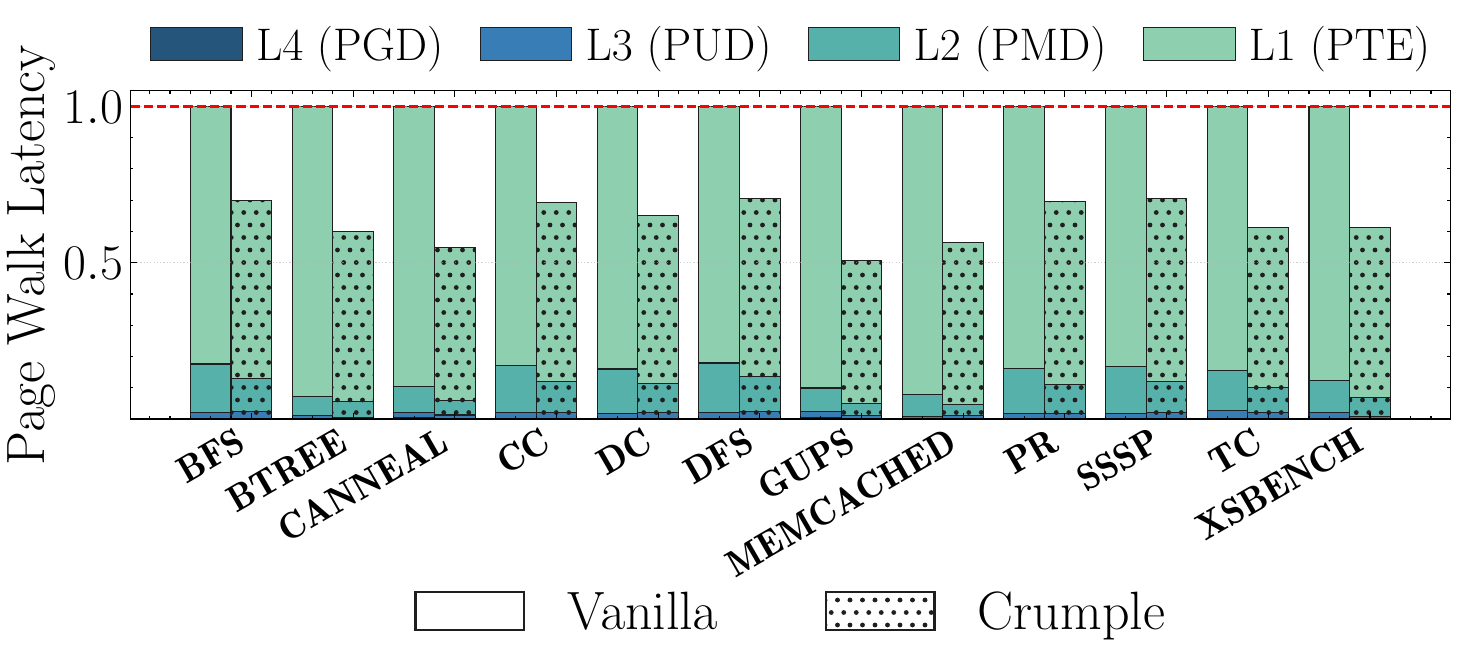}
    \caption{Page-walk latency by level, normalized to Vanilla (the baseline radix table).}
    \label{fig:walk_latency_by_level}
\end{figure}

However, our analysis shows that page-table-walk cost is usually dominated not by the full depth of the radix walk but by leaf-level fetches.
Across the memory-intensive workloads in our evaluation, leaf-level (L1) page-table pages account for about \BaselineLeafPageFracMin{} of all page-table pages.
Accordingly, Figure~\ref{fig:walk_latency_by_level} shows that leaf-level L1 access alone contributes \BaselinePteLatencyFracMin--\BaselinePteLatencyFracMax{} of total walk latency (\BaselinePteLatencyFracAvg{} on average), while L4 and L3 together never exceed \BaselineUpperLatencyFracMax{}.
Even for large workloads (128\,GiB), the leaf level still accounts for \BaselineScalingPteLatencyFracAvg{} of total walk latency.
This happens because modern processors’ page-walk caches (PWCs) usually capture upper-level entries and allow the walker to skip them, whereas leaf page-table entries (PTEs) are not cached in the PWC and must still be fetched through the data-cache hierarchy.
As a result, performance in practice is often not determined by the worst case of a full sequential walk, but rather by the cost of fetching lower-level (L1 and L2) PTEs.

Recent systems such as \FPT~\cite{DBLP:conf/asplos/0001VSB22}, \ECPT~\cite{DBLP:conf/asplos/SkarlatosKXT20}, and \DMT~\cite{DBLP:conf/asplos/00030CLKX24} reduce page-walk depth through level flattening, hash-based direct lookup, and virtual-memory-area (VMA)-guided skipping, respectively.
For example, \ECPT restructures the page table as a cuckoo hash table, so that a walk usually reduces to a hash followed by a single page-table page access.
This fully collapses the sequential page-table walk, but does not substantially change the cost of fetching the leaf PTE.
\DMT and \FPT similarly reduce page-table walks to 1--2 page accesses, but still require fetching leaf PTEs.
Thus, the latency of fetching leaf PTEs remains in all three systems.

We take a different approach: rather than reducing walk depth, we target the cost per entry by compressing the entries themselves.
We present \defn{\SystemFullName}\SystemAlias, a radix-tree page-table design that preserves standard walk semantics while replacing full page frame numbers (PFNs) in PTEs with compact encodings.
These compressed PTEs pack more entries into each cache line at every level of the page table, including the leaves.
\PaperSystem is a hardware-software co-design that pairs new OS mechanisms for page placement, huge pages, and cross-process sharing with lightweight MMU extensions for arithmetic PTE decoding and packed PWC caching.
In our proposed configuration, \PaperSystem uses 2-byte PTEs, increasing the effective entry density of the PWC and data cache by up to 4$\times$ and reducing the memory footprint of leaf-level PTEs by 75\%.
Figure~\ref{fig:walk_latency_by_level} shows that this reduces the latency of accessing all levels of the page table.

\PaperSystem compresses PFNs via a technique known as \defn{tiny-pointer allocation} (TP allocation), which was introduced in~\mbox{\cite{DBLP:journals/talg/BenderCFKT25}} and first applied to address translation by Mosaic Pages~\cite{DBLP:conf/asplos/GosakanHKMMSTWB23,DBLP:journals/micro/HanGKMMSTWBBCFGJKP24} to coalesce contiguous leaf translations inside TLB entries.
TP allocation hashes each page (specifically, the PID+VPN) to a small set of candidate physical locations, so that instead of storing a full pointer, the compressed PFN stores only the chosen index within that set.
Mosaic Pages largely retains a conventional page table with 8\,B PTEs.\footnote{Mosaic Pages proposed replacing the leaf level with ToC entries to make TLB refills efficient, rather than to improve cache performance. This was not evaluated or implemented in their published artifact.}

However, applying TP allocation to page tables complicates OS memory management, especially sharing across processes and huge-page support, neither of which is supported by Mosaic Pages.\footnote{Mosaic Pages proposed huge-page hardware support only, not OS.}
Sharing is difficult because hashing with the PID maps different processes to different candidate sets so they cannot reference the same physical frame, which \PaperSystem addresses with a register lookup table that substitutes the original owner's PID during decode so shared pages can keep compressed PTEs.
Huge page support is difficult because hashing each VPN independently scatters consecutive pages rather than placing them contiguously, which \PaperSystem addresses with a unified allocation pool that aligns slots into contiguous huge pages.
For unsupported types of mappings, \PaperSystem pairs a conventional fallback page table with a range filter that avoids walking both tables unnecessarily.

\PaperSystem is transparent to user applications and preserves standard virtual-memory interfaces.
However, it does require substantial changes to OS memory management to support TP allocation, compressed page-table management, huge-page allocation, and page migration, as well as changes to fork and fault handling.
By contrast, \PaperSystem requires only modest hardware changes: it modifies the page-table walker to decode compressed PTEs, adapts the PWC to store both regular and compressed PTEs, and adds a few registers and logic for the lookup-table and range-filter boundaries.

This paper makes the following contributions:
\begin{enumerate}[topsep=0pt]
    \item An analysis across diverse workloads showing that most page-walk latency comes from leaf-level PTEs.
    \item A PTE compression technique based on TP allocation that replaces standard 8\,B PTEs with compressed 2\,B PTEs.
    \item \PaperSystem, a compressed radix-tree page table with support for denser caching, multi-process sharing, and huge pages.
    \item A full-system implementation on x86 in Linux, evaluated using the state-of-the-art EMT-based research toolchain~\cite{DBLP:conf/osdi/Chai00WCS00TX25}.
\end{enumerate}

We evaluate \PaperSystem on a diverse suite of memory-intensive workloads.
\PaperSystem achieves a geometric-mean page-walk speedup of \TPWalkSpeedupGeoMean\ and an execution speedup of \TPExecutionSpeedupGeoMean\ over the standard four-level radix page table.
Its $4\times$ entry compression reduces user-space page-table memory by \TPUserSpaceMemSaving.
The lookup-table mechanism extends these benefits to multi-process Linux workloads involving fork and shared memory, achieving a mean execution speedup of \TPExecutionSpeedupLinuxGeoMean.
Synthesis and routing show that \PaperSystem decoding fits within one cycle per walked level at \TPMaxFreq\ on the page-walk critical path.

\section{Understanding Page-Table-Walk Cost}
\label{sec:background}

Page-table walks are a well-known source of translation overhead, but we show that this cost is not uniform across levels.

\subsection{Address Translation and Radix Page Tables}
\label{subsec:address_translation}
\begin{figure}[!htbp]
    \centering
    \includegraphics[width=1.05\columnwidth]{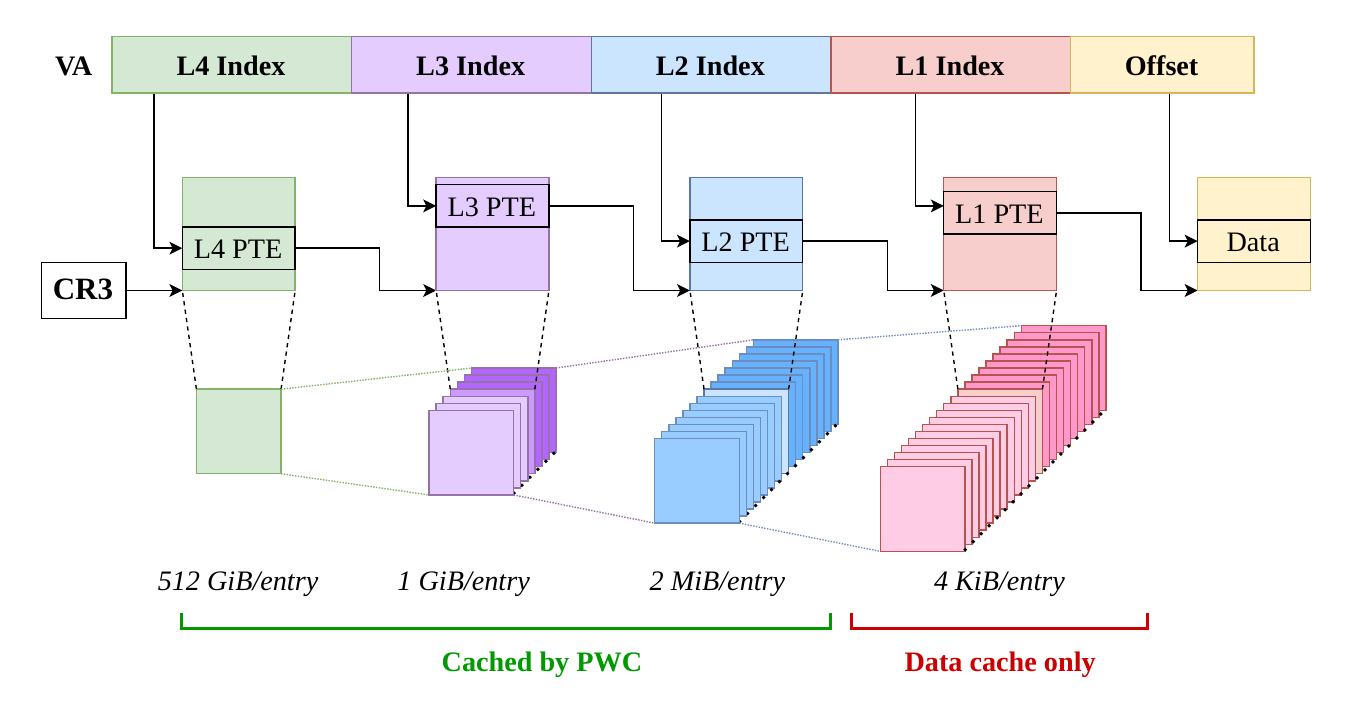}
    \caption{Virtual memory translation in x86-64 page tables.}
    \label{fig:radix-walk}
\end{figure}

Modern x86-64 processors translate virtual addresses through a four-level radix page table~\cite{IntelManual2025,AmdManual2026} (Figure~\ref{fig:radix-walk}).
A 48-bit virtual address splits into four 9-bit indices and a 12-bit page offset, with each index selecting one of 512 entries in a 4\,KiB page-table page (L4--L1).
Starting at \texttt{CR3}, the hardware walker traverses L4--L1 sequentially, checking each entry's protection and status flags and extracting the next level's physical address until L1, whose entry points to the target data page.
The processor caches completed translations in the Translation Lookaside Buffer (TLB), so the walker is only invoked on TLB misses.

Modern processors include Page Walk Caches (PWC)~\cite{IntelManual2025}, a small set of dedicated caches that store recently accessed upper-level page table entries.
The PWC is probed from the lowest level upward (L2, then L3, then L4)~\cite{IntelManual2025,AmdManual2026}, and the walk resumes from whichever level hits, skipping all levels above it.
Each remaining level's access is then served by the memory hierarchy.\footnote{This varies by architecture: Intel starts with the L1D cache and AMD starts with the L2 cache. We follow prior work and start from L1~\cite{DBLP:conf/asplos/00030CLKX24,DBLP:conf/asplos/0001VSB22}.}
Crucially, the PWC covers only upper-level entries, so the leaf-level L1 entry must always be fetched through the data cache hierarchy. 

\subsection{Latency is Dominated by Fetching Leaf PTEs}
\label{subsec:leaf_bottleneck}

The 512-way fan-out at each level (Figure~\ref{fig:radix-walk}) creates an asymmetry in page table size across levels.
Unless the virtual address space is very sparsely populated, there will be many more L1 pages than L2 pages, and L2 pages than L3 pages, etc.
Across the workloads in our evaluation (\S\ref{sec:evaluation}), which span graph analytics, key-value stores, and scientific kernels, L1 pages consistently account for around \BaselineLeafPageFracMin~of all page table pages, while upper-level pages (L4 and L3) contribute negligible footprint.

\begin{figure}[!htbp]
    \centering
    \includegraphics[width=\columnwidth]{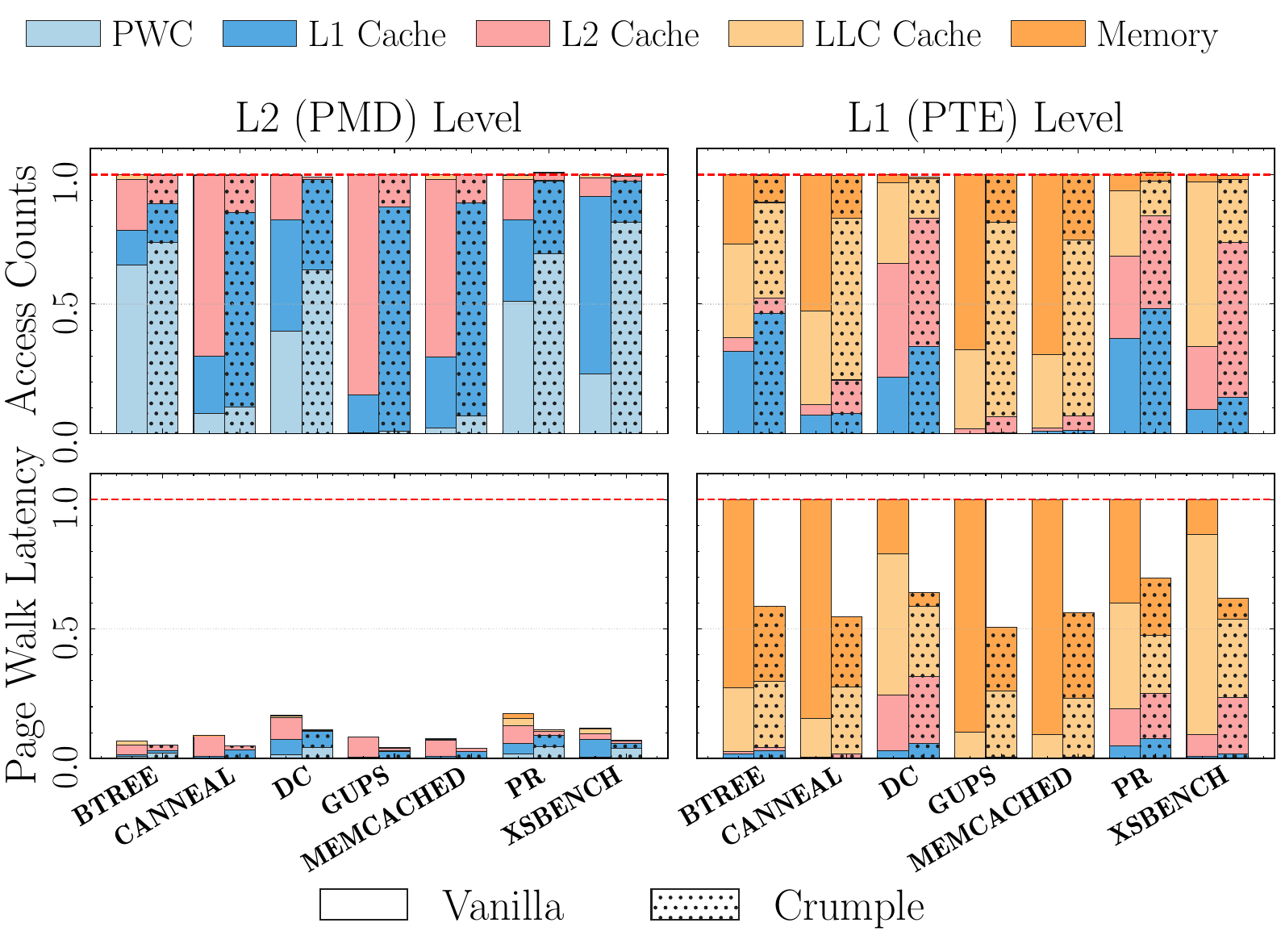}
    \caption{Access breakdown (top) and latency breakdown (bottom) across the memory hierarchy for L2 (left) and L1 (right). Access counts normalized to Vanilla by level, latency normalized to Vanilla L1 total. }
    \label{fig:access_latency_breakdown_combined}
\end{figure}

 This asymmetry translates directly into walk latency.
Over these workloads,
the L1 leaf level alone accounts for \BaselinePteLatencyFracMin--\BaselinePteLatencyFracMax~of total walk latency (\BaselinePteLatencyFracAvg~on average), while L4 and L3 combined never exceed \BaselineUpperLatencyFracMax~(Figure~\ref{fig:walk_latency_by_level}). 
This is because there are relatively few upper-level entries and these are well served by the PWC and data caches.
Leaf-level entries, by contrast, are orders of magnitude more numerous, have no PWC coverage (\S\ref{subsec:address_translation}), and routinely miss into the LLC or main memory~(Figure~\ref{fig:access_latency_breakdown_combined}).
As a result, in many settings the leaf-level fetch is the dominant cost of page-table walks.

\subsection{Related Work}
\label{subsec:related_work}

\mypara{Mosaic Pages.}
Mosaic Pages~\cite{DBLP:conf/asplos/GosakanHKMMSTWB23,DBLP:journals/micro/HanGKMMSTWBBCFGJKP24} increases effective TLB reach by packing several virtually contiguous base-page translations into one TLB entry using tiny-pointer allocation~\cite{DBLP:journals/talg/BenderCFKT25,DBLP:journals/jacm/BenderCFKT23,DBLP:journals/pacmmod/0001BCFKTJ23}.
\PaperSystem uses a similar allocation technique to target a different component of address-translation cost, page-table walks.

\mypara{Increasing TLB Reach.}
Other systems increase effective TLB reach through coalesced
translations and related hardware support~\cite{DBLP:conf/micro/PhamVJB12,DBLP:conf/isca/KarakostasGACHM15,DBLP:conf/hpca/PapadopoulouTSM15,DBLP:conf/isca/ParkHJH17,DBLP:conf/isca/YanLNB19,DBLP:conf/hpca/PhamBEL14,DBLP:conf/asplos/CoxB17,DBLP:conf/micro/MaratheGRSJ17,DBLP:journals/taco/ChenTYYC23}. These techniques reduce miss frequency, but memory-intensive workloads can still incur substantial off-TLB translation overhead~\cite{DBLP:conf/isca/BarrCR10,DBLP:conf/isca/BarrCR11,DBLP:conf/micro/Bhattacharjee13,DBLP:conf/asplos/Bhattacharjee17,DBLP:conf/hpca/BhattacharjeeLM11,DBLP:conf/asplos/BhattacharjeeM10}. \PaperSystem is compatible with this direction because compressed page-table entries reduce the cost of the walks that remain.

\mypara{Walk-Depth Reduction.}
As discussed in \S\ref{subsec:leaf_bottleneck}, a large class of designs reduces translation cost by shortening the walk path through hashing, level flattening, or upper-level skipping~\cite{DBLP:conf/isca/HuckH93,DBLP:conf/sosp/TalluriHK95,DBLP:conf/sigmetrics/YanivT16,DBLP:conf/asplos/SkarlatosKXT20,DBLP:conf/hpca/StojkovicMSXT23,DBLP:conf/micro/KwonLPJTH24,DBLP:conf/asplos/0001VSB22,DBLP:conf/isca/BarrCR10,DBLP:conf/micro/Bhattacharjee13,DBLP:conf/micro/MargaritovUBG19,DBLP:conf/asplos/00030CLKX24,DBLP:journals/ibmrd/JannMLGOJVE18,DBLP:conf/iwmm/Ainsworth021}.
\PaperSystem instead targets the cost of walked levels through compressed page-table entries.
We discuss the potential composability of these techniques in \S\ref{sec:discussion}.

\mypara{Huge Pages.}
A closely related line of work improves the deployability of huge pages under fragmentation and allocation constraints~\cite{DBLP:conf/osdi/NavarroIDC02,DBLP:conf/isca/BasuGCHS13,DBLP:conf/hpca/DuZCMM15,DBLP:conf/osdi/KwonYPRW16,DBLP:conf/asplos/PanwarPG18,DBLP:conf/asplos/PanwarBG19,DBLP:conf/isca/0001CKKBH20,DBLP:conf/osdi/HunterKTGMR21}.
Huge-page mappings shorten the walk by terminating at an upper page-table level, but the terminal entry at that level must still be fetched.
\PaperSystem can still reduce this cost by compressing entries at that terminal huge-page level.

\mypara{Cache-Assisted Translation.}
Some prior designs retain translation metadata in on-chip caches through L2/LLC page-table prioritization, LLC pinning, or L2 translation caching~\cite{DBLP:conf/asplos/0001VSB22,DBLP:journals/access/KwonLH22,DBLP:conf/micro/KanellopoulosNB23}.
These cache policies are orthogonal to page-table layout and compose directly with \PaperSystem, which packs $4\times$ more entries per cache line.

\mypara{Pipeline Redesigns and Specialized Compression.}
Other works either substantially redesign the address-translation pipeline itself~\cite{DBLP:conf/pldi/SuchyCHD20,DBLP:conf/asplos/SuchyGKCHNCBCHC22,DBLP:conf/isca/AlamZEE17,DBLP:conf/micro/KanellopoulosBS23,DBLP:conf/ics/ZhangSRL10,DBLP:conf/isca/0003BOBFP21} or compress translation entries only for restricted-capacity I/O and compressed-memory systems~\cite{DBLP:journals/access/TranKH25,DBLP:journals/access/TranH26,DBLP:conf/micro/PanwarLBLJCCBJ22,DBLP:conf/isca/PanwarLCJ24}.

\mypara{Nested Virtualization and 2D Walks.}
Virtualized systems incur additional translation overhead because nested paging traverses both guest and host page-table structures. Prior work mitigates this bottleneck through nested-structure caching and collapsing~\cite{DBLP:conf/asplos/BhargavaSSM08,DBLP:conf/isca/AhnJH12,DBLP:conf/micro/GandhiBHS14,DBLP:conf/asplos/LimN20,DBLP:conf/IEEEpact/00010SDDX23}, parallelized nested translation~\cite{DBLP:conf/asplos/Stojkovic0KXT22}, NUMA-local page-table placement~\cite{DBLP:conf/asplos/PanwarABBGG21}, and dynamic switching between nested and shadow paging~\cite{DBLP:conf/vee/WangZWLL11,DBLP:conf/isca/GandhiHS16}.
We discuss extending \PaperSystem to virtualized systems in \S\ref{subsec:extensions}.

\section{Tiny-Pointer Allocation}
\label{sec:tp_allocation}

\PaperSystem uses tiny-pointer allocation to compress PFNs.
Tiny pointers were introduced in~\cite{DBLP:journals/talg/BenderCFKT25} and were first used to compress PFNs in~\cite{DBLP:journals/micro/HanGKMMSTWBBCFGJKP24,DBLP:conf/asplos/GosakanHKMMSTWB23}.
This section reviews the technique and describes the specific variant used in \PaperSystem.

It may not be obvious why a special allocation technique is required to compress PFNs.
A naive approach would be to simply truncate the PFN, but this would restrict the addressable physical memory.
A less naive approach divides physical memory into bins and hashes each VPN to a prescribed bin, compressing the PFN by encoding only the slot within that bin.
This is the high-level idea behind tiny pointers: if one can restrict which PFNs a given VPN can be assigned to, fewer bits suffice to encode the information.

However, this simple hash-to-a-bin approach has a key difficulty.
To get substantially shorter PFNs, one needs very small bins---for example, 256-frame bins for 8-bit PFNs.
With such small bins, load imbalance becomes significant: some bins would overflow while others are underutilized.

The tiny-pointer allocator in this paper, a simplification of those in~\cite{DBLP:journals/talg/BenderCFKT25}, solves this by using a \defn{power-of-two-choices} load-balancing scheme: the allocator hashes each VPN to \emph{two} random bins, and allocates a PFN from whichever bin is less utilized.
Power-of-two-choices load-balancing schemes~\cite{DBLP:conf/icalp/TalwarW14,DBLP:journals/siamcomp/AzarBKU99,DBLP:conf/focs/0001K22,10.14778/3819518.3819542} are able to achieve high space utilization with very small bins, which is exactly what we need. 

With this high-level overview in mind, we present a more formal introduction to tiny pointers below. 

\subsection{Tiny Pointers}
\label{subsec:tp_tiny_pointer}
Tiny-pointer allocation associates each item $x$ with a unique identifier, which we call its \defn{key}. 
(For example, if $x$ is a data page, a natural key would be the VPN for $x$.)
Using hashing, the key $k$ determines a small ordered set of $A$ candidate locations, $P(k)$, where the item can be placed.
Keys must be unique across allocations to avoid artificial conflicts: if multiple items share a key, they are forced to compete for the same small candidate set $P(k)$, increasing the likelihood of allocation failure.
After an item is allocated to the $j$th location in $P(k)$, $j$ becomes the \defn{tiny pointer} for $x$.

Concretely, tiny-pointer allocation uses a data structure called a \defn{dereference table}, which is a fixed-size array of $n$ slots that supports the following operations: $\textsc{Allocate}(k)$ assigns a slot to key~$k$ and returns its tiny pointer~$p$; $\textsc{TP-Decode}(k, p)$ dereferences the tiny pointer and recovers the slot address; and $\textsc{Free}(k, p)$ releases the slot.
The key is never stored in the dereference table; the caller must supply it at every operation.
Crucially, $\textsc{TP-Decode}$ is a pure computation: it resolves the slot address from $k$ and $p$ via hash functions, with no memory access.

\subsection{TP Allocation and Decode}
\label{subsec:tp_alloc_decode}

We next describe the concrete \TP allocation and decode mechanism used in \PaperSystem.

\mypara{Organization and Allocation.}
Physical memory is organized into $B$ \emph{logical bins}, each holding $M$ page frames. 
Pages within a bin need not be physically contiguous. 

Given a key, the allocator computes two candidate bins using independent hash functions: $b_0 = h_0(\textrm{key}) \bmod B$ and $b_1 = h_1(\textrm{key}) \bmod B$. 
The page is placed in whichever candidate bin has more free slots (breaking ties arbitrarily).
A TP allocation fails when neither bin contains a free slot.
An $L$-bit tiny pointer uses 1 bit to specify a choice between two bins and the remaining $L-1$ bits specify a slot within the bin, where $L = \lceil\log_2(M)\rceil + 1$.
We further reserve two special values: one for NULL and one for zero page.
We use $M = 127$, yielding $L = 8$.
The allocator then returns the \TP value:
\begin{equation}
    \text{TP} = H_\textrm{sel} \circ S_\textrm{idx},
\end{equation}
where $H_\textrm{sel}$ is the bin selector and $S_\textrm{idx}$ is the offset in the bin. 

\mypara{Decode.}
\begin{figure}[!htbp]
    \centering
    \includegraphics[width=\columnwidth]{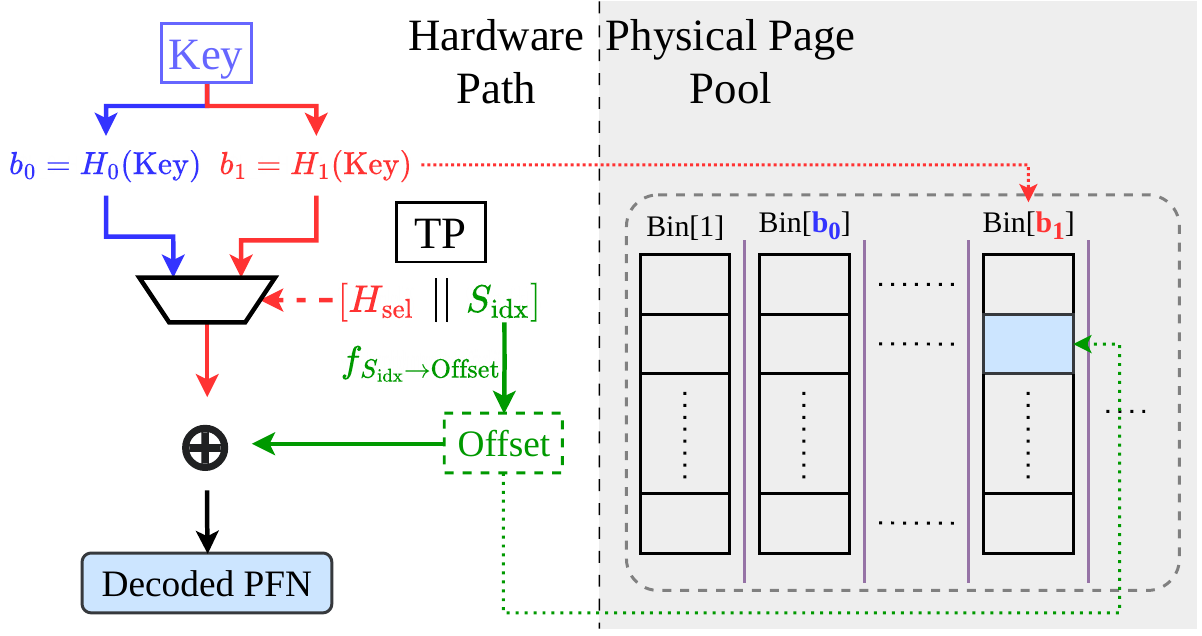}
    \caption{TP-Decode process. The decoder selects the appropriate hash function ($H_\textrm{sel}$), computes the bin base address, and uses the slot offset ($S_\textrm{idx}$) to recover the physical address.}
    \label{fig:system-decode}
\end{figure}
Figure~\ref{fig:system-decode} shows how the decoder uses the key and TP value to compute the bin index, $H_\textrm{sel}(\textrm{Key}) \bmod{B}$, and the slot offset, $S_\textrm{idx}$, from which it computes the full physical address.
This requires only hashing and arithmetic.

\section{PTE Compression in \PaperSystem}
\label{sec:Design}

\PaperSystem is a radix page table that uses PFN compression (\S\ref{sec:tp_allocation}) to compress PTEs in order to achieve better cache efficiency.
We will see that this compression is straightforward to apply to private anonymous mappings with common control-bit configurations, but difficult to apply to others.
We refer to mappings that support \PaperSystem PTE compression as \defn{TP-supported} mappings and those that do not as \defn{TP-unsupported}.
For compatibility, \PaperSystem stores TP-supported mappings using compressed entries in a primary table (described next) and TP-unsupported ones in a traditional \defn{fallback} table (\S\ref{sec:OS_functionality}).

\subsection{Compressing PTEs with Tiny Pointers}
\label{subsec:design_compressed_PTE}

A conventional PTE stores a physical frame number together with a set of control bits~\cite{IntelManual2025}.
\PaperSystem compresses both parts.

\mypara{Compressed PFNs.}
\PaperSystem compresses the PFN field by allocating data and page-table pages with a TP-allocator and storing the resulting tiny pointer instead of the full PFN.
The tiny-pointer key needs to be unique across all mappings in the system but available for decoding during page-table walks.

For data pages, a natural choice is the VPN $v$ of the page.
$v$ is known when the tiny pointer needs to be decoded, and it is unique within the process.
Similarly, all the mappings covered by a page-table page share a common prefix $b$ which is unique within the process as well.
To make these unique across the system, we concatenate them with the process ID (\PID) $p$, so that for data pages, the key is $p \concat v$ and for page-table pages, the key is $p \concat b$.
System-wide uniqueness matters because common regions such as the stack and heap are mapped at similar virtual addresses across processes.
If the candidate set for these mappings only depended on the VPN, then all of them would have to be allocated in the same candidate set, which would fill up.
The OS retains each \PID{} until all mappings allocated under it are freed.

As discussed in Section~\ref{sec:tp_allocation}, we use tiny pointers of length $L = 8$, divided into a 1-bit bin selector and a 7-bit slot index.
Special values are reserved for null pointers for non-existent translations and zero-page mappings.
As a result, \PaperSystem reduces the stored PFN from 40 bits to an 8-bit tiny pointer.

\mypara{Control Bits.}
A 64-bit PTE consists of a 40-bit PFN together with 24 control and software bits (including unused slots).
Compressing the PFN alone reduces entry size by a factor of 2, but further compression requires reducing the number of control bits stored explicitly.
To do this, \PaperSystem divides the control bits into \defn{restricted} control bits, which in common applications are nearly always 0 or nearly always 1, and \defn{unrestricted} control bits, which are not.
\PaperSystem only stores the unrestricted control bits and assumes default values for the restricted ones.
Mappings which require non-default values for restricted control bits are TP-unsupported and stored in the fallback table.
The exact unrestricted control-bit set is OS-dependent.
The full retained control-bit sets for our Linux prototype are described in \S\ref{subsec:impl-linux}, and we discuss the broader implications of this tradeoff in \S\ref{sec:discussion}.

The resulting \PaperSystem entry format at every level is 16 bits: an 8-bit tiny pointer and the 8 unrestricted control bits. We refer to this format as the \defn{\TinyPTE}.

\mypara{Radix Structure.}
Because \PaperSystem uses 16-bit \TinyPTEs, a 4\,KiB page-table page now holds 2048 entries rather than 512, so each non-root level indexes 11 bits of the virtual address.
This increased per-page fanout changes the radix organization of the page table.
The resulting 4-level radix tree uses a fan-out of 8--2048--2048--2048 ($3{+}11{+}11{+}11=36$ index bits plus 12 offset bits for the 48-bit virtual address space).
Because the top-level page uses only 8 of its 2048 slots, extending to a 56-bit address space ($4 \times 11 + 12$) requires no additional levels, approaching the coverage of a standard \emph{5-level} page table.

\begin{figure}[!htbp]
    \centering
    \includegraphics[width=\columnwidth]{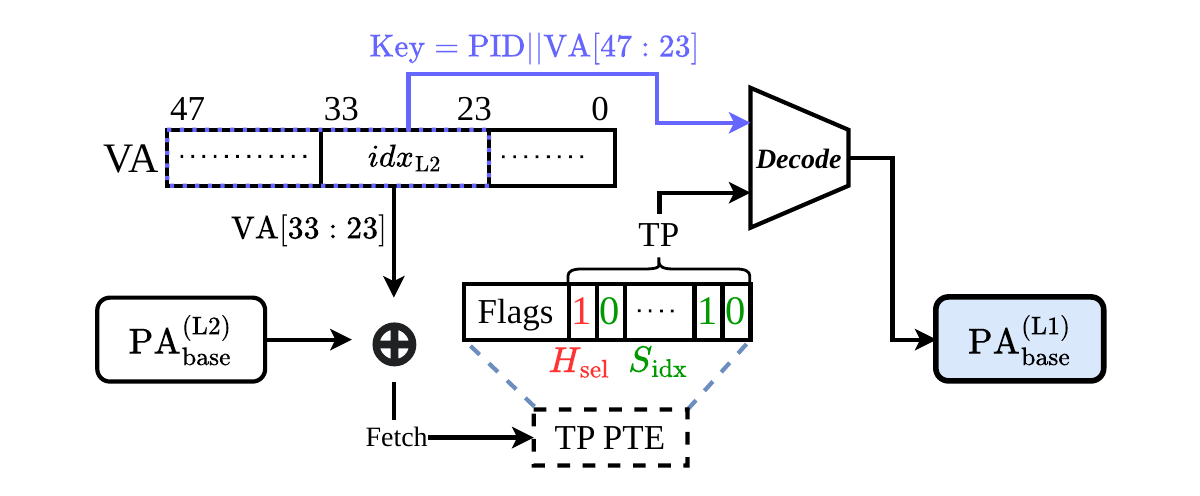}
    \caption{One \PaperSystem walk step from an L2 page-table page to an L1 page. The walker uses $\VA[33{:}23]$ to select a \TinyPTE in the L2 page, then applies \textsc{TP-Decode} to the tiny pointer and the key $\PID\concat\VA[47{:}23]$ to recover the physical address of the L1 page.}
    \label{fig:system-walk}
\end{figure}

\mypara{Page Table Walk with \TinyPTEs.}
\PaperSystem preserves the standard radix-walk structure: at each level, the walker fetches one \TinyPTE and applies \textsc{TP-Decode} to recover the physical address of the next level (Figure~\ref{fig:system-walk}).
At the leaf level, the same mechanism recovers the physical address of the target data page instead.
Because TP decode requires no additional memory access, the \PaperSystem walk preserves the one-fetch-per-level structure of radix page-table walks while replacing PFN dereference with an arithmetic tiny-pointer decode.

\subsection{Caching and PWC Organization}
\label{subsec:design_caching}

Beyond reducing individual entry size, this compression has a cascading effect on cache performance. 
Each 4\,KiB page now holds 2048 entries rather than 512, so each page covers more virtual address space.
For example, an L1 \SystemAbbr{} page-table page covers 8\,MiB of virtual address space rather than 2\,MiB, and an L2 page covers 16\,GiB rather than 1\,GiB.
Similarly, each 64\,B cache line in the data cache holds 32 PTEs instead of 8, increasing the effective density. %

The compressed \TinyPTE format also extends the efficacy of the Page Walk Cache (PWC) and enables a denser organization. 
\PaperSystem adapts the PWC as a \defn{Unified PWC}, which stores both regular entries and \defn{Table-of-Content} (ToC) entries.

\begin{figure}[!htbp]
    \centering
    \includegraphics[width=\columnwidth]{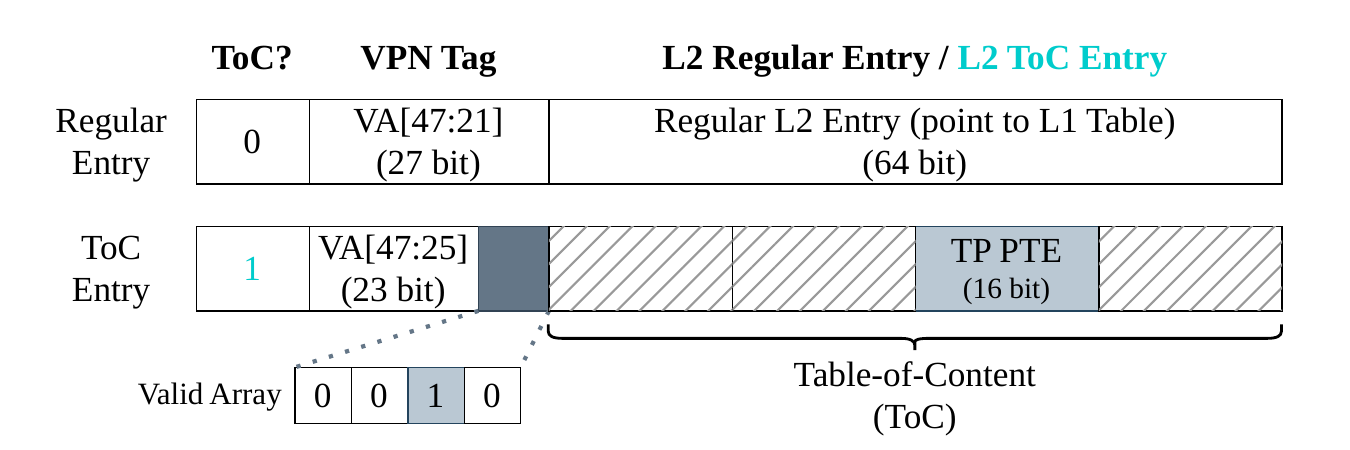}
    \caption{L2 Unified PWC structure. Each ToC entry stores four packed \TinyPTEs.}
    \label{fig:system-toc-pwc}
\end{figure}

Figure~\ref{fig:system-toc-pwc} shows the Unified \PWC organization for L2.
Each slot stores either a regular entry or a ToC entry.
For a ToC entry, one slot tag covers four \TinyPTEs rather than a single cached entry. 
With 16-bit \TinyPTEs, the L1 fanout is 2048, and so the L2 tag is \(\VA[47{:}23]\).
A lookup for the compressed primary table uses \(\VA[24{:}23]\) to select one packed \TinyPTE and uses \(\VA[47{:}25]\) as the slot tag.
A lookup for a regular entry uses \(\VA[47{:}21]\) as the tag.

Because a ToC entry tag identifies four packed \TinyPTEs, a slot-level tag can match even when the selected packed entry is invalid.
Therefore, each ToC entry has a 4-bit Valid Array, one per \TinyPTE. 
An access is a hit only if the slot tag matches and the valid bit is set. 
Replacement policy is unchanged: a ToC entry is treated as one cache slot, any access to one of its packed \TinyPTEs updates that slot's replacement state, and eviction removes the entire packed entry together.

Each Unified PWC slot adds a one-bit type field, but ToC entries also reduce the required tag width because each slot covers a larger virtual-address region, especially at L3 and L4.
Under a nearly unchanged hardware budget, a Unified PWC increases per-slot virtual-address coverage from 2\,MiB to 32\,MiB at L2, from 1\,GiB to 64\,GiB at L3, and from 512\,GiB to 128\,TiB at L4.
This larger effective reach reduces the number of distinct upper-level entries that must remain resident and increases the likelihood of PWC hits.

\section{OS Design}
\label{sec:OS_functionality}

This section describes how \PaperSystem integrates with operating-system functionality to support real-world memory management requirements beyond basic address translation.

\subsection{TP Pool Layout and Memory Management}
\label{subsec:OS_pool}

The \TP pool ideally spans all usable physical memory. 
In practice, physical address spaces contain fixed hardware holes (e.g., legacy MMIO gaps).
These are handled at pool initialization during bootup by recording a compact static list of hole extents (analogous to the Linux Sparsemem model~\cite{sparsemem2019LWN,memmodel2026}). 
The decode step adds a precomputed cumulative offset to skip past each hole.

\mypara{Huge Page Support.}
In the radix-tree structure itself, \PaperSystem naturally supports huge pages by allowing upper-level entries to point directly to data pages by setting the Page Size (\texttt{PS}) control bit.
The challenge is allocating contiguous huge pages and regular pages from the same memory pool using a TP allocator.
We address this by reorganizing the \TP pool into a strided, multi-dimensional structure where pages within the same bin are not physically contiguous but instead spaced at a fixed stride. 

\begin{figure}[!htbp]
    \centering
    \includegraphics[width=\columnwidth]{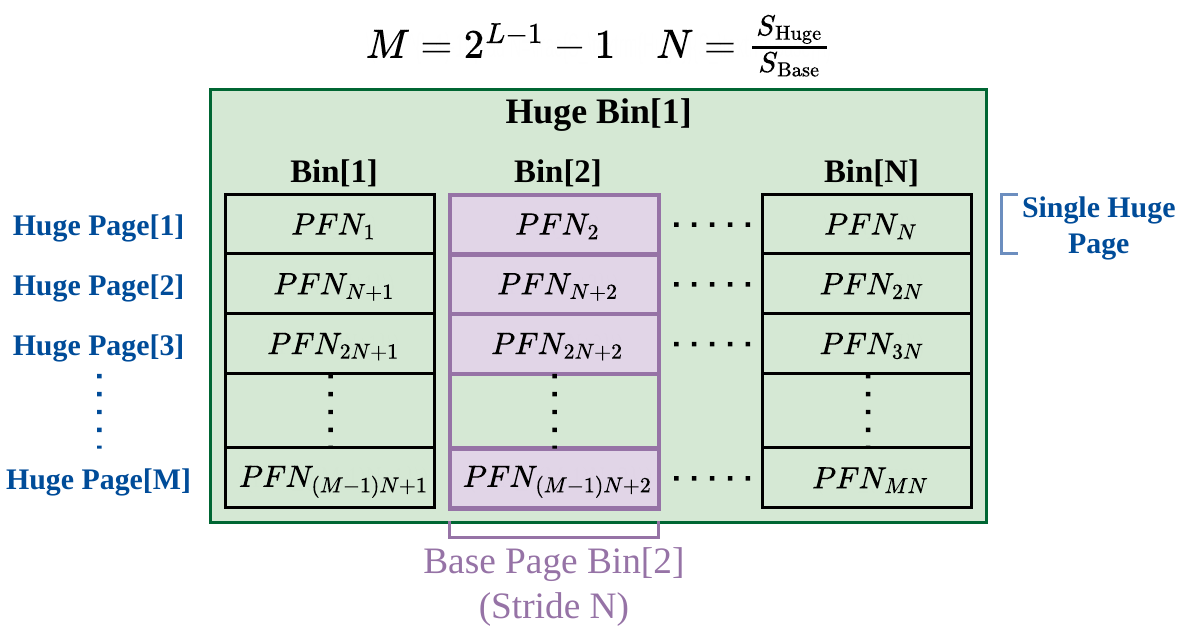}
    \caption{Supporting huge pages in \PaperSystem with a strided TP pool. Consecutive base-page bins are grouped into a Huge-Bin, where each row is a contiguous huge page.}
    \label{fig:system-hugepage}
\end{figure}

Figure~\ref{fig:system-hugepage} illustrates a 2-D layout of the \TP pool that supports two page sizes, Base and Huge, where Huge consists of $N$ Base pages.
Each bin contains $M$ Base pages with a physical stride of $N$. 
A huge page can be allocated by selecting the same slot index across $N$ consecutive bins. 
We group these $N$ consecutive bins into a \emph{Huge-Bin}.
Huge-page allocation then applies the same TP-allocation rule at the Huge-Bin granularity: the \TP value identifies which candidate Huge-Bin was selected together with the shared slot index used across its bins.
Critically, this encoding preserves arithmetic-only address decode.
This design can be extended to multiple huge page sizes by adding logical dimensions to the layout (e.g., 3-D for two huge page sizes).

\mypara{Allocation Policy.}
\PaperSystem supports transparent huge-page (THP) allocation alongside regular-page allocation in the same \TP pool.
The allocator places regular pages bottom-up and huge pages top-down, so that the two regions grow toward each other while limiting fragmentation (\S\ref{subsec:thp}, \S\ref{app_subsec:thp-fragmentation}).
Explicit huge pages can be supported separately through a reserved huge-page portion, analogous to HugeTLBfs, by reserving top rows across all bins for huge-page allocation.

\mypara{In-Place Huge-Page Splitting.}
Splitting a huge page in place (e.g., on partial \texttt{munmap} or \texttt{mprotect}) creates a TP-key mismatch: its frames were placed in a Huge-Bin using the huge-page VA prefix rather than each subpage's 4\,KiB VPN, so a normal L1 decode would probe different bins.
Because L1 entries are already leaves and do not need \texttt{PS} to terminate a walk, in a huge-page split, the OS points the L2 entry (\texttt{PS}${}=0$) to a newly allocated L1 page-table page whose 2048 \TinyPTEs copy the huge page's \TP value with \texttt{PS}${}=1$.
An L1 entry with \texttt{PS}${}=1$ decodes the huge page's base PFN from \PID{} and the huge-page prefix before adding the subpage offset, effectively emulating the huge-page translation, so that the frames do not need to be migrated and the PTEs can still be compressed.
Switching to individual L1 entries, however, lets subpages update permissions, be freed, or be reallocated (by setting \texttt{PS}${}=0$ and performing a standard TP allocation) independently.
This design prevents performing migration during huge-page splits, while preserving the compressed entries.

\mypara{Concurrency.}
\PaperSystem supports concurrent base- and huge-page allocations in the shared pool using fine-grained per-bin locks and lightweight per-row metadata.
Both paths synchronize via compare-and-swap on this metadata: base pages lock only their candidate bins, whereas huge pages reserve an empty row and lock its $N$ bins.
This allows base-page allocations to scale across cores, whereas huge-page allocations incur higher synchronization cost across all $N$ bins (\S\ref{app_subsec:pool-concurrency}).

\mypara{Reclaim.}
As discussed in \S\ref{subsec:tp_alloc_decode}, a TP allocation fails when neither candidate bin contains a free slot.
At low \TP-pool utilization, this indicates a very unlucky collision pattern, and \PaperSystem proceeds by allocating elsewhere using the fallback table.
Such failures are exceedingly rare; for example, none were observed in the core evaluation.
At high \TP-pool utilization, however, this likely reflects genuine memory pressure, and \PaperSystem reclaims memory directly or in the background.
Prior work shows that reclaim and swap overhead remains modest in TP-allocation systems~\cite{DBLP:journals/talg/BenderBCFJKKMPTVW25,DBLP:conf/asplos/GosakanHKMMSTWB23,DBLP:conf/spaa/Bender0DFHH0KKP25} (\S\ref{app_subsec:tp-length-sensitivity}).

\mypara{Migration and NUMA/Tiering.}
\PaperSystem supports page migration within a page's two candidate bins: the OS moves the page to an available slot in either bin and updates the \TP value in the PTE, with the key and decode path remaining unchanged.
Similarly, huge-page compaction can vacate a strided row without falling back by moving its movable pages to other slots within the same bins.
Migration to an arbitrary frame outside the two candidate bins requires a fallback to a standard PTE entry.

The strided pool layout can extend naturally to NUMA and tiered (e.g., CXL) memory topologies.
Slots within a bin can be distributed across NUMA nodes or memory tiers, and the OS expresses placement and hot/cold tiering policy through slot selection or intra-bin slot swaps within the candidate bins, though partitioning a bin's $M$ slots across many domains reduces per-domain capacity and can increase fallback under skewed local pressure.

\subsection{Multi-Process Support}
\label{subsec:OS_mp_support}

Sharing is fundamentally difficult in tiny-pointer allocation because each mapping is constrained to a small, key-derived candidate set of physical locations.
Moreover, each mapping must use a unique key in order to avoid competition for the same candidate set, which is why the key includes the \PID{}.
When multiple mappings must refer to the same underlying page, their candidate sets generally do not align, so they cannot both use compressed PTEs with their different keys.
As a result, without using the \LUT described below, all shared mappings are TP-unsupported.

\mypara{Fallback Table.}
TP-supported mappings may use compact \TinyPTEs in the primary table, while TP-unsupported mappings require standard entries in the fallback table.
\PaperSystem performs page-table walks sequentially, first in the primary table, then in the fallback (except when directed by the range filter, see \S\ref{subsec:OS_range_filter}).
This is because \PaperSystem uses a unified PWC (\S\ref{subsec:design_caching}), so parallel walks would cause cache pollution.
During runtime, each mapping resides in at most one table: only an absent primary entry (\texttt{P}${}=0$) triggers the fallback walk (including to locate 64-bit swap entries), whereas a permission violation on a present entry faults immediately.

\mypara{LUT Support.}
Many common multi-process sharing patterns, such as \texttt{fork}-based sharing, preserve the same virtual address across processes.
When two processes map the same page at the same virtual address, \PaperSystem uses a compressed PTE by using a lookup table (\LUT) to substitute another process's PID during \TP decode.
The OS maintains the \LUT as a small per-process table (4--8 entries) alongside other process metadata and loads the scheduled process's \LUT target \PID{}s into dedicated per-core privileged registers (\LUT registers) on context switches, analogous to \texttt{CR3}.

\begin{figure}[!htbp]
    \centering
    \includegraphics[width=\columnwidth]{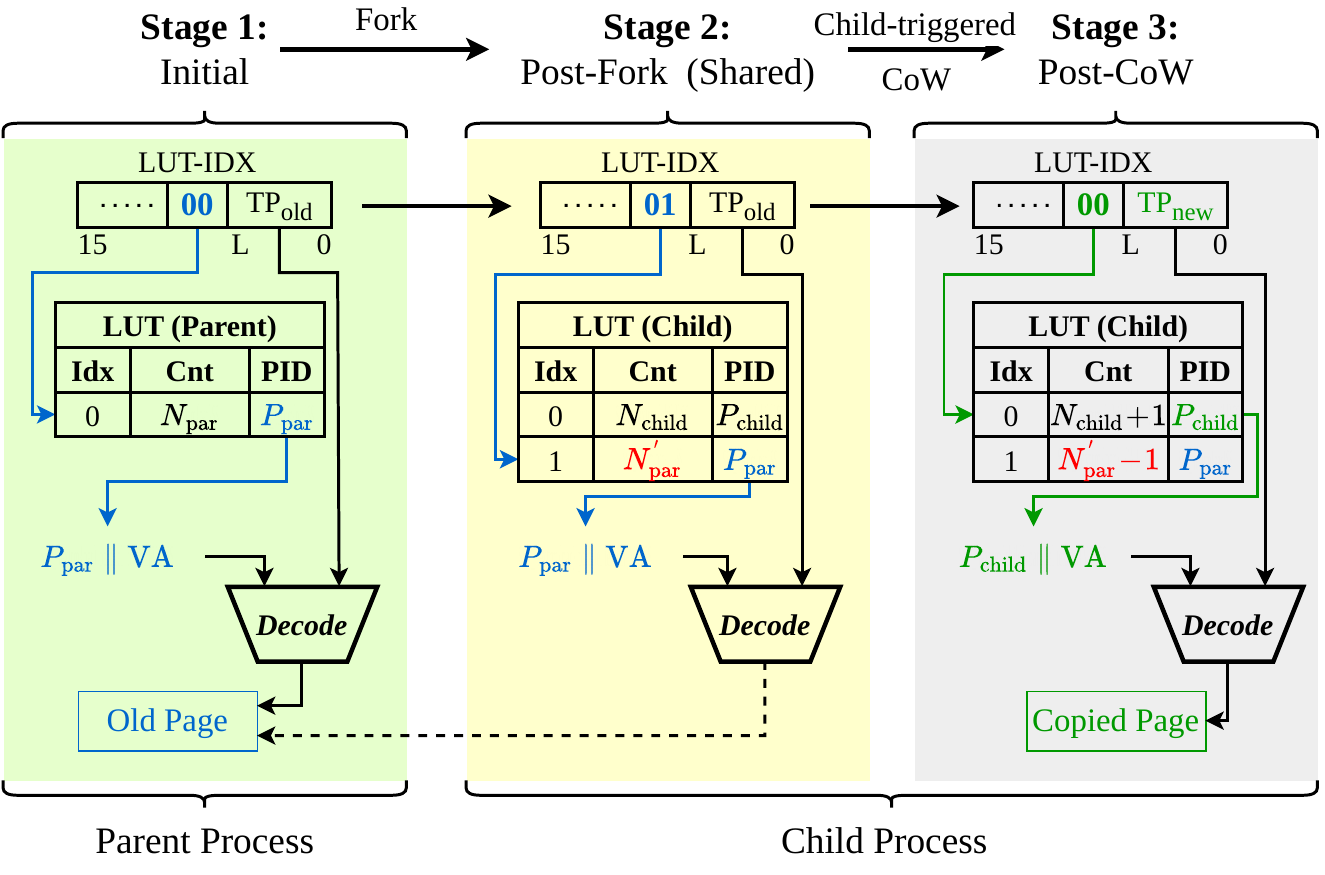}
    \caption{Example evolution of the \LUT during \texttt{fork} and CoW. Inherited entries are retagged from the child's \PID{} to a parent \PID{} after \texttt{fork} using \texttt{LUT-IDX} bits, and then returned to the child's \PID{} ($P_\textrm{child}$) when the child performs a CoW.
    }
    \label{fig:system-LUT}
\end{figure}

As shown in Figure~\ref{fig:system-LUT}, each \LUT entry stores a target PID and a reference count. 
The reference count records how many \TinyPTEs in the current process use that \LUT entry, allowing the OS to estimate the cost of replacing that entry when adding another entry to the \LUT.
Correspondingly, the \TinyPTE reserves a small index field (\defn{LUT-IDX}) from its control bits that selects an \LUT entry.

For standard private memory, the \TinyPTE uses \texttt{LUT-IDX}${}=0$, and  
by convention, \LUT{}[0] always stores the current process's own PID.

\mypara{Fork and CoW.}
When a process forks, the child shares the parent's physical memory layout (Figure~\ref{fig:system-LUT} stage 2).
On fork, \PaperSystem populates the child's \LUT{}[1] with the parent's PID ($P_\textrm{par}$).
The child's page tables are populated by copying the parent's PTEs, with their \texttt{LUT-IDX} set to 1.
When the child accesses a shared page, the hardware retrieves $P_\textrm{par}$ from the \LUT and forms the key $P_\textrm{par} \concat \VA$, allowing it to correctly use the parent's tiny pointer.
On a Copy-on-Write (CoW) fault:
\begin{itemize}
    \item \textbf{Child Writes First} (Figure~\ref{fig:system-LUT} stage 3):
    The OS allocates a new private page using the child's key.
    The \TinyPTE is updated to point to this new page, and its \texttt{LUT-IDX} is reset to 0.
    The reference count for \LUT{}[1] is decremented.
    
    \item \textbf{Parent Writes First:}
    The OS allocates a new page using the parent's key and updates the \TinyPTE to point to it.
    The original page remains accessible to the child via \LUT{}[1].
    If the child later writes to it, it is then the sole remaining owner, so the fault follows the vanilla fast \texttt{CoW} path and restores writability without allocating another page.
\end{itemize}

More broadly, the \LUT enables a \TinyPTE to reference physical pages allocated under a different process's key, provided the virtual address is the same.
This supports both deeper fork chains and shared anonymous mappings between processes which preserve virtual addresses.

\mypara{\LUT Management.}
Across repeated \texttt{fork}s, the child preserves the parent's active \LUT entries and adds $P_\textrm{par}$ to a free \LUT slot, updating the \texttt{LUT-IDX} of \TinyPTEs owned by the parent accordingly.
When a process with a full \LUT performs a \texttt{fork}, the child evicts the entry with the smallest reference count, and installs its \TinyPTEs in the fallback table.
OS forks already flush the \TLB{} and \PWC{}, which prevents stale translations resulting from \LUT updates.
In practice, deep dependency chains are rare, since \texttt{exec()} replaces the memory layout and clears \LUT dependencies. 

\mypara{Shared Anonymous Mappings.}
\PaperSystem supports inherited shared anonymous mappings that retain the same virtual addresses across processes.
The OS records the creator's PID in the shared-memory object's metadata (e.g., \texttt{shmem\_inode\_info} in Linux).
It combines this PID with the virtual page number to form the allocation key, regardless of which process first faults on the page.
When another process faults on an existing shared page, the OS uses an \LUT entry containing the creator's PID and reconstructs the \TP value from the page's PFN and this key to install a local \TinyPTE.
If no \LUT slot is available, the OS installs the mapping in the fallback table.

\subsection{Range Filter}
\label{subsec:OS_range_filter}

Modern OSes organize virtual memory into coarse-grained regions, such as heap, stack, and mmap areas~\cite{linuxProc_pid_maps,linuxVMA}.
\PaperSystem uses this existing layout by attempting the TP walk only in a small specified set of virtual-address regions (\defn{TP-first regions}), and directly using the fallback in the remaining \defn{fallback-only regions}.
\PaperSystem then uses a \defn{range filter} which uses the region boundaries to select which walker is attempted first. 
By using only a small number of TP-first regions, the filter can be implemented with high-order-bit checks or a small amount of fixed comparator logic.

\section{Implementation}
\label{sec:implementation}

This section describes the implementation, integration with the OS, and hardware evaluation support.

\subsection{Integration with Linux} \label{subsec:impl-linux}
We implement \PaperSystem's allocation and page-table management in Linux v6.8.0 using approximately 25K lines of C.
All code was implemented with the assistance of OpenAI Codex~\cite{OpenAICodex} and reviewed by the authors, who take full responsibility for the accuracy of the prototype.
This implementation includes fault-time THP allocation and \LUT-based support for \texttt{fork}, CoW, and inherited shared anonymous mappings.
Much of this code adapts largely unrelated aspects of Linux's memory management operations to use \PaperSystem's smaller PTEs.

In our Linux prototype, we use a simple range filter with a coarse user/kernel split, and a 2-byte layout consisting of 6 control bits (\texttt{Present}, \texttt{Read/Write}, \texttt{Accessed}, \texttt{Dirty}, \texttt{PS}, \texttt{NX}), 2 \LUT index bits, and 8 bits for the \TP value.

\subsection{Hardware Changes}
\label{subsec:impl-emulation}
\PaperSystem requires three classes of hardware changes: modifications to the walker datapath, a reorganization of the Page Walk Cache, and a small amount of supporting state.

First, the \emph{walker} is extended with TP decode logic that recovers a physical address from a key and an $L$-bit TP value via tabulation hashing~\cite{Zobrist1990ICGA,DBLP:journals/jacm/PatrascuT12,DBLP:journals/siamcomp/ThorupZ12} and holds root pointers for both the primary and fallback page tables, analogous to CR3.
Second, the \emph{PWC} is reorganized as a Unified PWC (\S\ref{subsec:design_caching}).
Each PWC slot stores either four packed \TinyPTEs with a 4-bit valid array, or one standard 64-bit entry.
Third, \emph{for supporting state}, four per-core \LUT registers (matching the 2-bit \texttt{LUT-IDX}) hold the active process's target \PID{}s and are loaded by the OS on context switches.
Finally, the range filter uses two programmable boundary registers to select TP or a fallback walker upon a TLB miss.

\subsection{Hardware Emulation and Implementation}
To evaluate \PaperSystem's impact on address translation performance with the above hardware changes, we use an \EMT-based toolchain~\cite{DBLP:conf/osdi/Chai00WCS00TX25}, a state-of-the-art evaluation pipeline for virtual address translation research. 

The \EMT-based toolchain comprises two stages: (1) a modified \QEMU~\cite{DBLP:conf/usenix/Bellard05} with software MMU and a TCG plugin is used to capture instruction and memory traces, and (2) a modified DynamoRIO~\cite{DBLP:phd/ndltd/Bruening04} is used to replay these traces to simulate translation hardware.
We implemented a \PaperSystem-aware page table walker in \QEMU that follows the standard x86-64 walk protocol while accommodating \PaperSystem's radix structure and \TinyPTE format, TP-decode logic, fallback steering, and hardware lookup of OS-managed \LUT entries.

Captured traces in our experiments include instructions, memory accesses, and page walks from both the kernel and user space.
The walker operates on the \PaperSystem structures maintained by the Linux kernel.
Following \EMT, we emulate dedicated hardware storage for OS-managed \LUT entries using x86 model-specific registers (MSRs)~\cite{IntelManual2025}.

This setup allows us to evaluate \PaperSystem using real OS-level policies and data structures while simulating only the hardware components that are not present in current processors.

\section{Evaluation}
\label{sec:evaluation}

\subsection{Methodology}
\label{subsec:methodology}
Table~\ref{tab:exp-env} details the configuration of the simulated hardware environment~\cite{DBLP:conf/asplos/00030CLKX24,DBLP:conf/osdi/Chai00WCS00TX25}. 
Consistent with prior work and contemporary processors~\cite{DBLP:conf/asplos/0001VSB22,DBLP:conf/asplos/00030CLKX24,DBLP:conf/sp/0004CWFGKP25,IntelGranite2026}, page-table entries are cached in L1, L2, and the LLC, with page-table accesses starting at the L1 data cache.
Cache and memory latencies are modeled as inclusive access latencies.

\begin{table}[!htbp]
    \centering
    \caption{Simulated hardware configuration.}
    \label{tab:exp-env}
    \small
    \begin{tabular}{|p{0.03\columnwidth}p{0.2\columnwidth}|p{0.64\columnwidth}|}
        \hline
        \multicolumn{3}{|c|}{Processor and Memory Hierarchy}                                      \\
        \hline
        \multicolumn{3}{c}{}                                                \\[-0.8em]
        \hline
        \multicolumn{2}{|l|}{Cores}           & 1 active CPU  \\
        L1 & I/D-Cache     & 32\,KiB/core each, 8-way assoc, 4 cycles          \\
        L2 & Cache        & 1\,MiB per core, 16-way assoc, 14 cycles          \\
        LLC & Cache       & 22\,MiB shared, 11-way assoc, 50 cycles          \\
        \multicolumn{2}{|l|}{Memory}     & 200 cycles                                      \\
        
        \hline
        \hline
        \multicolumn{3}{|c|}{Translation Components}                         \\
        \hline  
        \hline      
        L1 & I/D-TLB       & 128/64 entries, 8-/4-way assoc   \\
        L2 & TLB          & 1536 entries, 12-way assoc                        \\
        \multicolumn{2}{|l|}{Page Walk Cache} & 3 levels, 4-4-16 entries per level, 1 cycle    \\
        \hline
    \end{tabular}
\end{table}

\begin{figure*}[!htbp]
    \centering
    \includegraphics[width=\textwidth]{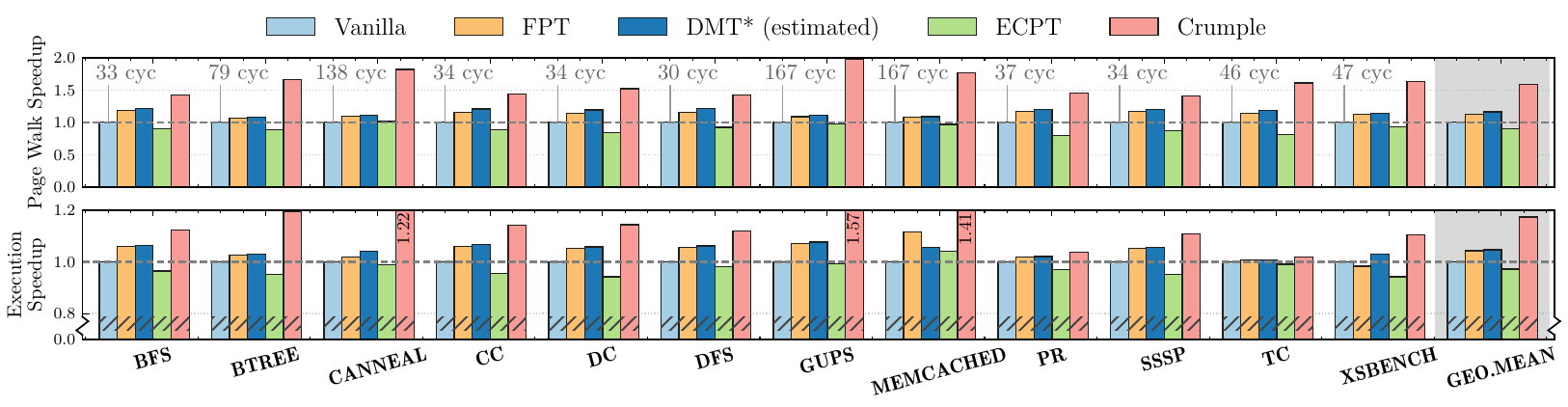}
    \caption{Page-walk speedup (top) and execution speedup (bottom) relative to Vanilla on Linux with 4\,KiB pages.
    }
    \label{fig:walk_ipc_speedup_combined-LINUX-QEMU}
\end{figure*}

We compare \PaperSystem against three state-of-the-art page-table baselines (\FPT~\cite{DBLP:conf/asplos/0001VSB22}, \DMT~\cite{DBLP:conf/asplos/00030CLKX24}, and \ECPT~\cite{DBLP:conf/asplos/SkarlatosKXT20}).
We evaluate the full \PaperSystem design alongside \EMT's full Linux implementations of \FPT and \ECPT in the same \EMT-based toolchain~\cite{DBLP:conf/osdi/Chai00WCS00TX25} (\S\ref{sec:implementation}), so all three traces intrinsically capture real-world penalties such as allocator fragmentation, hash collisions, and metadata cache pollution.
Because \DMT lacks a full-system kernel and walker implementation, we apply the methodology from \DMT's own paper which uses DynamoRIO~\cite{DBLP:phd/ndltd/Bruening04} replay of vanilla Linux traces to infer its translation behavior from a 4-level radix model.
This retains only Vanilla's terminal level PTE access cost, providing a conservative idealized baseline (\DMTeval) without reimplementing \DMT on Linux.\footnote{
The estimate retains vanilla Linux's kernel execution and does not model DMT-specific OS operations or their effects on cache behavior.}

We capture memory traces corresponding to an execution window of 1 billion user-space instructions, which include accesses from both kernel and user-space.
We use the first 300 million memory accesses to warm up the caches and TLBs, excluding them from the final performance measurements. 
For each application being evaluated, we use special instructions to mark the start and end of the measurement window~\cite{DBLP:conf/osdi/Chai00WCS00TX25}.
During trace replay, we account for design-specific address-calculation latencies in addition to the cache and \PWC{} latencies in Table~\ref{tab:exp-env}.
Based on our hardware evaluation (\S\ref{subsec:hardware-evaluation}), we charge \PaperSystem one decode cycle for each accessed \TinyPTE{} (including ToC hits in the Unified \PWC{}), and conservatively charge \ECPT one hash cycle per walk.

As discussed in~\cite{DBLP:conf/osdi/Chai00WCS00TX25}, IPC alone does not measure application speedup when different kernel implementations execute different numbers of instructions for the same application work.
Following \EMT's total-cycle methodology, we therefore report \textbf{\emph{execution speedup}}, defined as \(S_d = C_{\mathrm{Vanilla}} / C_d\) (higher is faster), where \(C_d\) is \EMT's simulated total user- and kernel-space cycles for design \(d\) during the measurement window (\S\ref{app_subsec:emt-cycle-model}).

Prior work has shown that TP allocation failures are exceedingly rare even at high utilization~\cite{DBLP:journals/micro/HanGKMMSTWBBCFGJKP24,DBLP:conf/asplos/GosakanHKMMSTWB23,DBLP:journals/talg/BenderBCFJKKMPTVW25,DBLP:journals/talg/BenderCFKT25}.
We therefore do not evaluate this, but note that in our experiments no allocation failures occurred.
We include a lightweight sensitivity study in \S\ref{app_subsec:tp-length-sensitivity}.

\mypara{Benchmarks and Applications.} Following prior studies~\cite{DBLP:conf/asplos/00030CLKX24,DBLP:conf/asplos/0001VSB22}, we use a diverse set of memory-intensive single-process workloads to evaluate steady-state address-translation performance.
Unless otherwise stated, this set includes seven 16\,GiB GraphBIG algorithms~\cite{DBLP:conf/sc/NaiXTKL15} (BFS, CC, DC, DFS, PR, SSSP, TC) for graph analytics, BTree~\cite{Btree2018} (10\,GiB) for index lookups, XSBench~\cite{XSBench2014} (20\,GiB) for Monte Carlo simulation, GUPS~\cite{GUPS2005} (16\,GiB) for synthetic random access, Canneal~\cite{DBLP:conf/IEEEpact/BieniaKSL08} (13\,GiB) for simulated annealing, and Memcached~\cite{Memcached2004} (22\,GiB) for in-memory key-value caching.
For workloads with distinct loading and running phases, we follow prior evaluations~\cite{DBLP:conf/asplos/SkarlatosKXT20,DBLP:conf/asplos/0001VSB22,DBLP:conf/asplos/00030CLKX24} and measure the post-loading running phase, as big-memory workloads typically allocate memory early and run as long-lived services~\cite{DBLP:conf/isca/BasuGCHS13} (full configurations in \S\ref{app_subsec:workload_details}).

We additionally evaluate six multi-process workloads (10--22\,GiB) to exercise the sharing patterns targeted by \PaperSystem's \LUT design.
Redis~\cite{redis} exercises \texttt{fork}-based snapshot sharing, where a \texttt{bgsave} child reads the parent's private dataset, and PostgreSQL~\cite{postgres} shares its buffer pool across worker processes.
We also adapt Memcached and three GraphBIG algorithms (BFS, CC, and SSSP) by replacing worker threads with forked processes accessing the dataset in shared memory.

\subsection{Page Walk Latency \& Application Speedup}
\label{subsec:latency}

Figure~\ref{fig:walk_ipc_speedup_combined-LINUX-QEMU} (top) reports \emph{page-walk latency} speedup across single-process workloads on regular 4\,KiB pages, normalized to the standard 4-level radix page table.
\PaperSystem achieves a geometric mean speedup of \TPWalkSpeedupGeoMean~over Vanilla, with individual workloads ranging from \TPWalkSpeedupRange.
Workloads with irregular access patterns, such as GUPS, Memcached, and Canneal, show the highest gains (\TPWalkSpeedupHighRange), whereas more regular ones such as PageRank (PR) show more modest improvements.
The primary table serves at least \TPPrimaryTableAccessRatioMin{} of page-walk requests in every evaluated workload, showing that in memory-intensive workloads, a large fraction of the critical page walks can use compressed PTEs.
See~\S\ref{app_subsec:primary_fraction} for per-workload percentages.

Figure~\ref{fig:walk_ipc_speedup_combined-LINUX-QEMU} (bottom) shows that \PaperSystem achieves a \TPExecutionSpeedupGeoMean{} geometric-mean execution speedup (\TPExecutionSpeedupRange), outperforming \DMTeval{} (\DMTExecutionSpeedupGeoMean), \FPT{} (\FPTExecutionSpeedupGeoMean), and \ECPT{} (\ECPTExecutionSpeedupGeoMean).
\ECPT shows a regression relative to Vanilla using our methodology.
Skarlatos et al.~\cite{DBLP:conf/asplos/SkarlatosKXT20} did not model page walks in the L1 data cache, and this methodology was later reproduced by \EMT~\cite{DBLP:conf/osdi/Chai00WCS00TX25}. 
We attribute \ECPT's regression to L1 data-cache pressure and miss overhead from parallel cuckoo probes~\cite{DBLP:conf/asplos/SkarlatosKXT20}.
If we start translation lookups at the L2 data cache for all systems, then \ECPT has similar relative performance to prior work~\cite{DBLP:conf/asplos/SkarlatosKXT20,DBLP:conf/osdi/Chai00WCS00TX25} across all evaluated workloads (\ECPTLTwoStartWalkSpeedupGeoMean{} page-walk and \ECPTLTwoStartExecutionSpeedupGeoMean{} execution speedup, see Figure~\ref{app_fig:mmu-to-l2}), while \PaperSystem still achieves \TPLTwoStartWalkSpeedupGeoMean{} and \TPLTwoStartExecutionSpeedupGeoMean.

Figure~\ref{fig:walk_latency_by_level} decomposes page walk latency by page table level. 
L4 and L3 contribute minimally to overall latency (less than \BaselineUpperLatencyFracMax{} in Vanilla), because they are well-cached throughout execution. 
By contrast, the leaf L1 level contributes \BaselinePteLatencyFracAvg\ of total walk latency on average, where \PaperSystem's largest latency reduction also occurs, achieving \TinyPteLevelSpeedupAvg{} average speedup.

\subsection{Cache Locality}
\label{subsec:locality}
We now examine the cache behavior of \PaperSystem relative to Vanilla to understand how its compressed layout improves performance.
\DMTeval, \FPT, and \ECPT are excluded here because they alter the walk structure itself to bypass or replace radix levels (\S\ref{sec:background}), leaving no comparable per-level breakdown.

\begin{figure}[!htbp]
    \centering
    \includegraphics[width=\columnwidth]{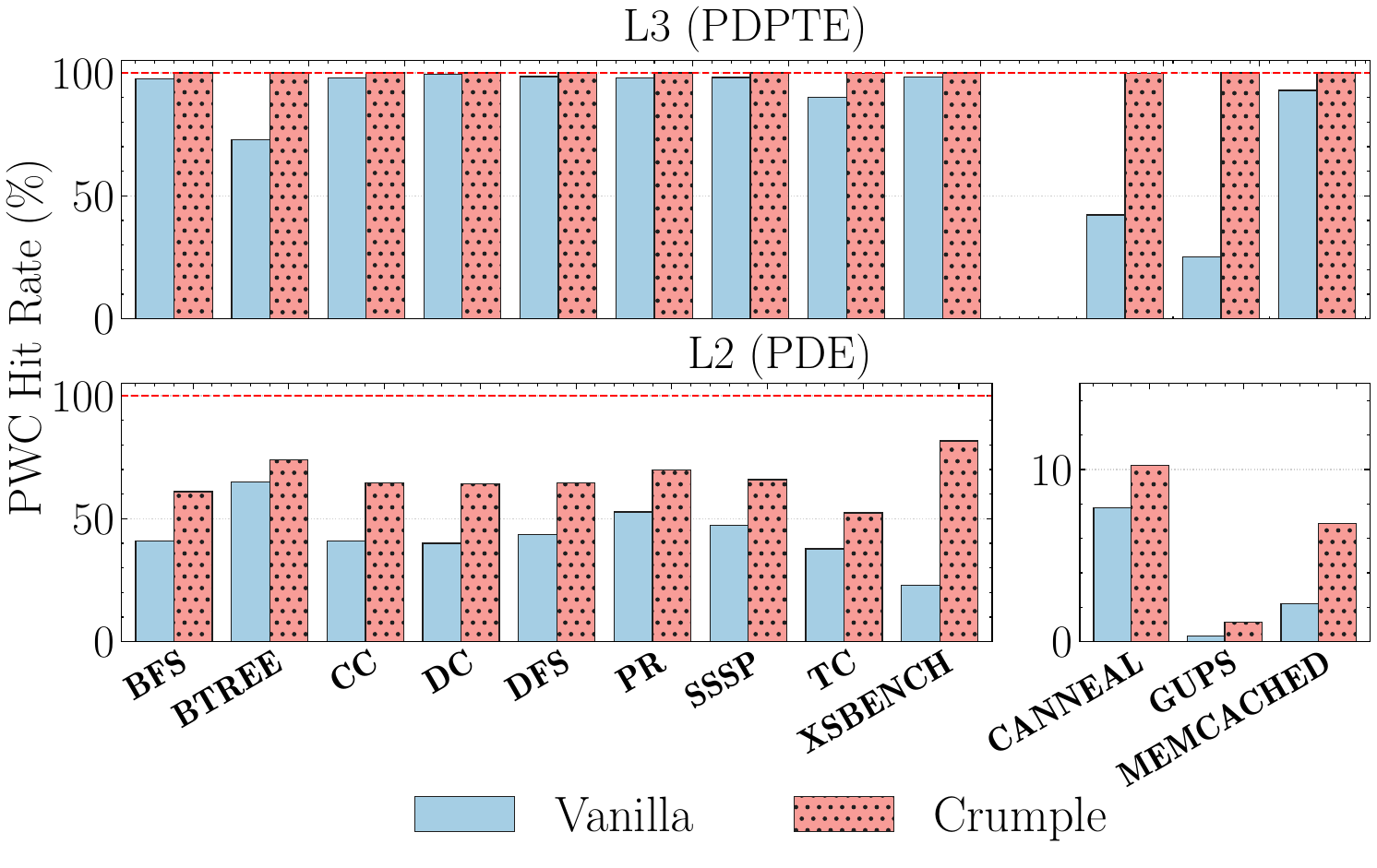}
    \caption{L2 and L3 PWC hit rates with 4\,KiB pages.}
    \label{fig:pwc-hit-rate}
\end{figure}

Figure~\ref{fig:pwc-hit-rate} shows the hit rates for the L2 and L3 PWC.
L4 is omitted because it contributes negligible latency (see Figure~\ref{fig:walk_latency_by_level}).
For the L2 PWC, \PaperSystem always improves on Vanilla, with an average of \TPPdeHitRateImprovAvg, because wider radix fan-out and packing four PTEs per PWC slot together expand per-slot reach (\S\ref{subsec:design_caching}).
\PaperSystem{} also improves L3 PWC hit rates (\TPPdpteHitRateImprovAvg{} on average), particularly for workloads with irregular access patterns such as Canneal (\TPPdpteHitRateImprovCanneal) and GUPS (\TPPdpteHitRateImprovGups).

Figure~\ref{fig:access_latency_breakdown_combined} shows a breakdown of cache accesses across a selected set of workloads (see Figures~\ref{app_fig:access-counts-ratio} and~\ref{app_fig:latency-normalized-stack} for all workloads).
The top row shows where L2 and L1 PTEs are found during translation normalized to total Vanilla accesses at each level.
The total counts remain nearly identical because both designs use a 4-level radix structure.

Across the sampled workloads, \PaperSystem shifts L1 page table entry accesses from slower levels (LLC and main memory) towards faster levels (L1/L2 caches). 
For example, in XSBench, \PaperSystem reduces memory and LLC accesses by \TPXsbenchPteSlowReduction~while increasing L1/L2 data cache hits by \TPXsbenchPteFastIncrease. 
These same effects are present for L2 page table entry accesses, although there are fewer total L2 accesses.

The bottom row of Figure~\ref{fig:access_latency_breakdown_combined} converts these into latency contributions by weighting each access with its cost, normalized to Vanilla L1 total latency.
By shifting L1 PTE lookups from memory and the LLC to faster cache levels, \PaperSystem achieves substantial latency reductions (\TinyPteLevelSavingsAvg{} on average at L1).

\subsection{Scaling Workload Size}
\label{subsec:scaling}

\begin{figure}[!htb]
    \centering
    \includegraphics[width=\columnwidth]{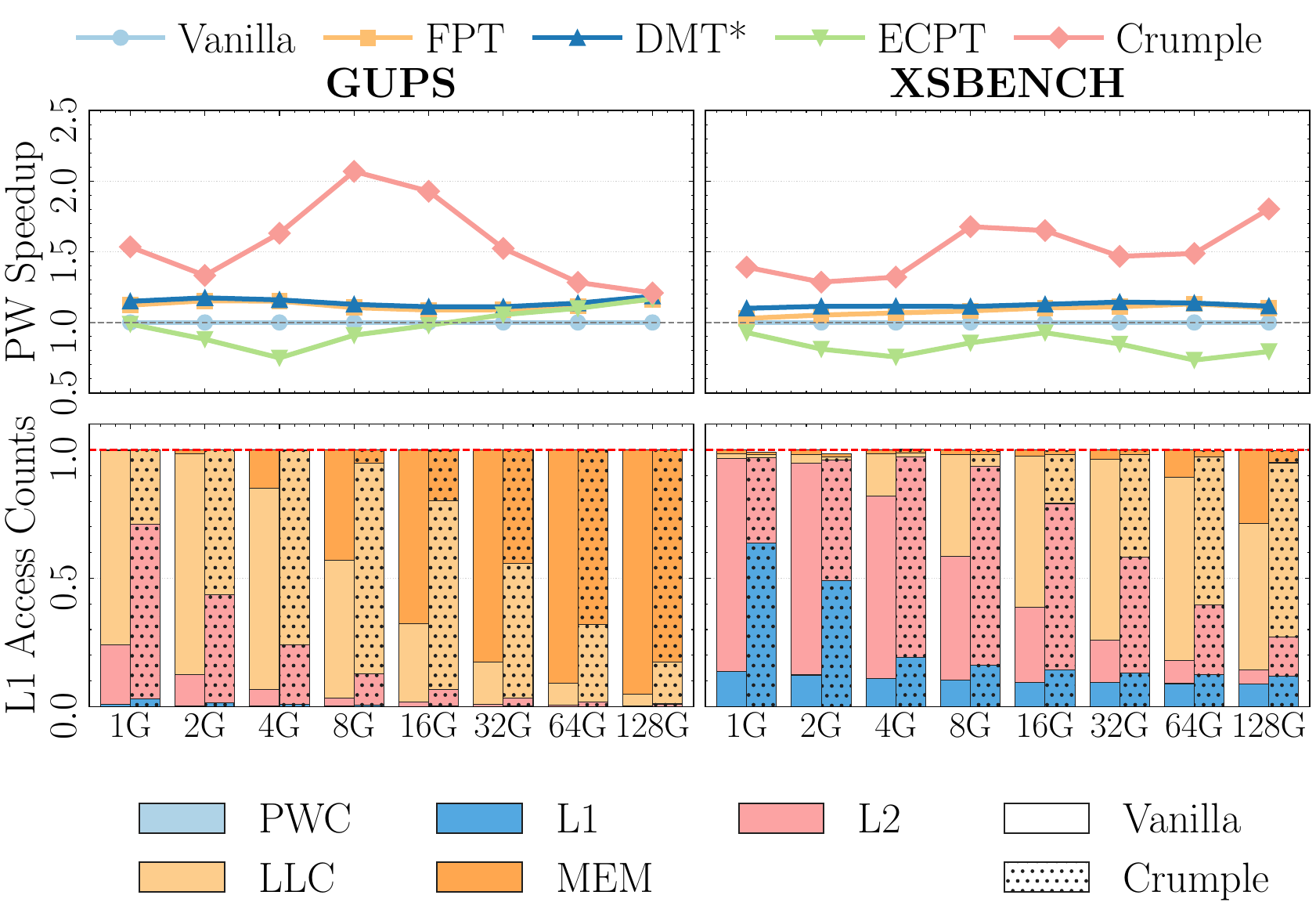}
    \caption{Scaling under 4\,KiB pages for GUPS and XSBench. Top: page-walk speedup vs.\ data size. Bottom: Normalized L1 PTE lookup distribution across the memory hierarchy.}
    \label{fig:scaling}
\end{figure}

To understand how performance changes as the workload memory footprint scales, we run GUPS and XSBench across increasing dataset sizes and report both page-walk speedup and normalized L1 PTE lookup distribution in Figure~\ref{fig:scaling}. 

For GUPS, \PaperSystem reaches \TPScalingWalkSpeedupGupsPeak\ page table walk speedup at \TPScalingWalkSpeedupGupsPeakSize\ and declines to \TPScalingWalkSpeedupGupsAtOneTwentyEightG\ at the largest size.
This reflects GUPS's nearly random-access pattern: even with a larger effective cache size, L1 PTEs rarely hit in cache as the working set grows.
At 128\,GiB, \PaperSystem performs \TPScalingGupsPteMemNormRatioAtOneTwentyEightG{} as many memory accesses as Vanilla for L1, up from \TPScalingGupsPteMemNormRatioAtSixteenG{} at 16\,GiB.

XSBench shows a different trend, where \PaperSystem's speedup increases from \TPScalingWalkSpeedupXsbenchAtOneG\ to \TPScalingWalkSpeedupXsbenchAtOneTwentyEightG. 
The L1 PTE lookup breakdown shows that Vanilla memory lookups grow from \BaselineScalingXsbenchPteMemNormAtOneG\ to \BaselineScalingXsbenchPteMemNormAtOneTwentyEightG{}, while \PaperSystem grows from \TPScalingXsbenchPteMemNormAtOneG\ to \TPScalingXsbenchPteMemNormAtOneTwentyEightG.
Thus, Vanilla accesses memory more frequently than \PaperSystem as the working set increases.
In comparison, \FPT, \DMTeval, and \ECPT's improvements are largely stable across working-set size, only increasing slightly for the largest sizes.

These results highlight how \PaperSystem's performance benefit is derived from the cacheability of PTEs, especially L1 PTEs, which can be substantial even as working set size scales.

\subsection{Page-Table Memory Footprint}
\label{subsec:memory}
Because of its compressed layout, \PaperSystem on average reduces user-space page-table memory footprint by \TPUserSpaceMemSaving{} across all single-process workloads.
Overall, \PaperSystem achieves \TPMemTotalSavingsRange{} (average \TPMemTotalSavingsAvg) total page-table memory savings, since the current prototype only applies \TinyPTEs to user-space mappings (see Figure~\ref{app_fig:memory-consumption} for more detail).

\subsection{Multi-Process Workloads}
\label{subsec:multi-process} 

We evaluate \PaperSystem's \LUT-based sharing support on six multi-process workloads (\S\ref{subsec:methodology}) and report page-walk and execution speedups relative to Vanilla.
Because \PaperSystem leaves Linux's scheduler unchanged, each process executes nearly the same share of the 1B user-instruction window as in Vanilla (within \TPMPUserShareMaxDiff), confirming matched multi-process progress.
As an ablation, we also implement \TPFB, a variant without \LUT-based sharing, which installs inherited mappings in the child's fallback page table at \texttt{fork}.

\begin{figure}[!htbp]
    \centering
    \includegraphics[width=\columnwidth]{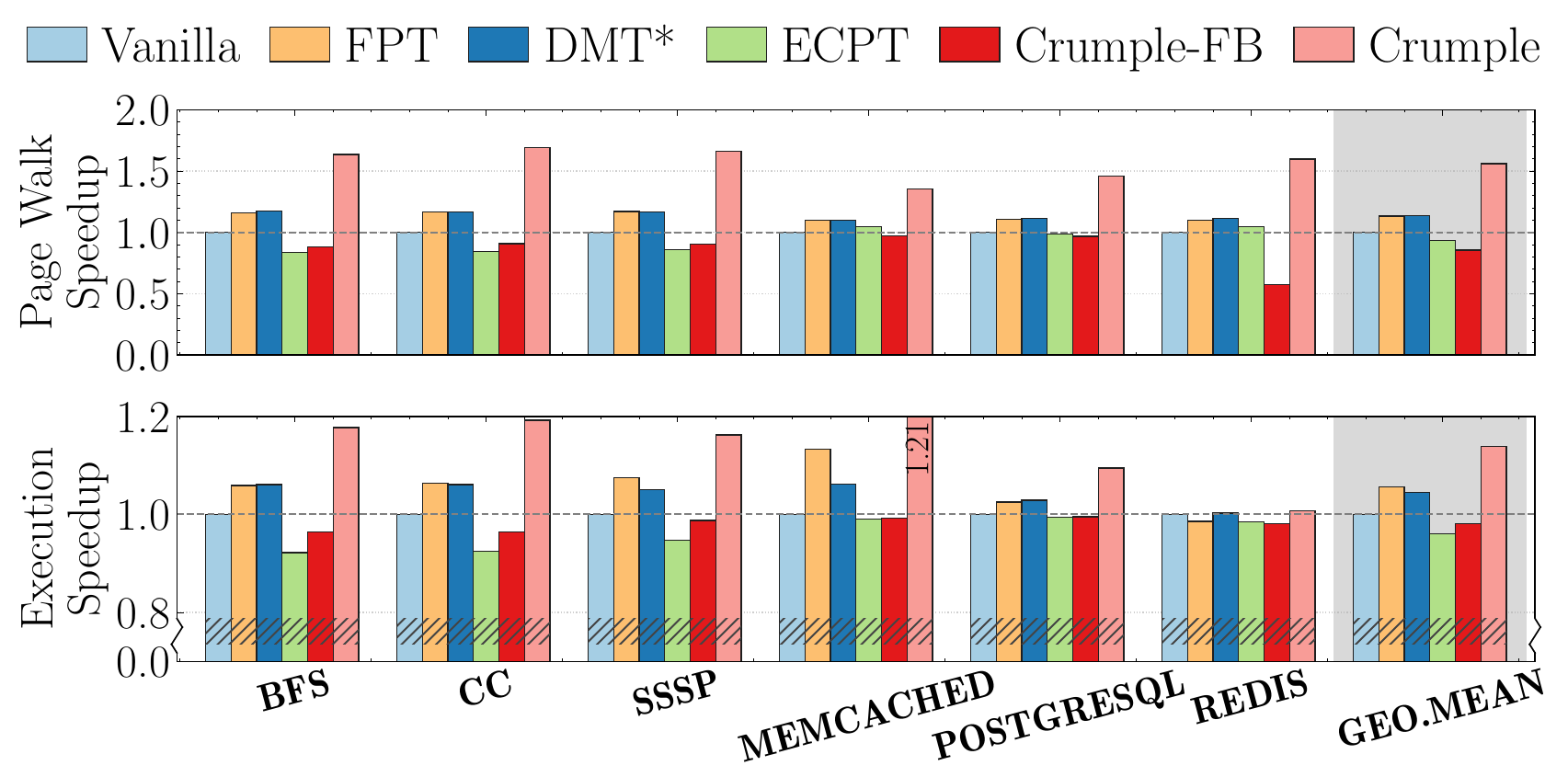}
    \caption{Page-walk speedup (top) and execution speedup (bottom) relative to Vanilla for multi-process workloads.}
    \label{fig:linux-walk-speedup}
\end{figure}

Figure~\ref{fig:linux-walk-speedup} shows that \PaperSystem achieves geometric mean page-walk and execution speedups of \TPWalkSpeedupLinuxGeoMean{} and \TPExecutionSpeedupLinuxGeoMean{} respectively, across the six workloads.
Execution gains are largest for Memcached and the graph workloads, while Redis shows smaller gains because it is less translation-bound.
In contrast, \TPFB regresses relative to Vanilla, with mean page-walk and execution speedups of \TPFBWalkSpeedupLinuxGeoMean{} and \TPFBExecutionSpeedupLinuxGeoMean{}, respectively.
Execution speedup also reflects changes in page-walk frequency and kernel execution, so it does not fully follow the same trend as average page-walk latency.

We attribute \TPFB's regression to the additional translation overhead of accessing inherited mappings through the fallback table (\TPFBFallbackWalkFracRange{} of walks).
However, these mappings are in the TP-first region (since they are TP-supported for the parent), so the range filter (\S\ref{subsec:OS_range_filter}) cannot prevent a failed TP walk before falling back.
In comparison, by retaining compressed entries for inherited mappings in the primary table, the \LUT avoids these additional walks (less than \TPFallbackWalkFracUpper{}) and preserves \PaperSystem's translation benefits across \texttt{fork}.
Because sibling workers reference the same parent or creator \PID{}, \LUT consumption scales with \texttt{fork}-chain depth rather than worker count: all six workloads require only one shared \LUT slot regardless of worker parallelism, matching common server patterns (e.g., snapshot children and pre-forked worker pools) where deeper chains typically invoke \texttt{exec()} (\S\ref{subsec:OS_mp_support}).

\subsection{Performance with THP}
\label{subsec:thp}
Using huge pages typically improves address-translation performance by improving TLB reach and reducing page-walk depth.
Nonetheless, \PaperSystem can still compress PTEs and improve page-walk performance with huge pages enabled.

In this experiment we evaluate \PaperSystem with THP enabled.
\FPT is configured with its L3+L2 flattening mode, and we use TCMalloc for all workloads to improve THP utilization.
All baselines use standard 2\,MiB huge pages, whereas \PaperSystem natively maps 8\,MiB huge pages at L2 due to its 8--2048--2048--2048 radix layout (see \S\ref{subsec:fork-overhead} for small-region granularity tradeoffs).
To make the workloads translation-bound, we scale up the workload sizes to 64--128\,GiB.

\begin{figure}[!htbp]
    \centering
    \includegraphics[width=\columnwidth]{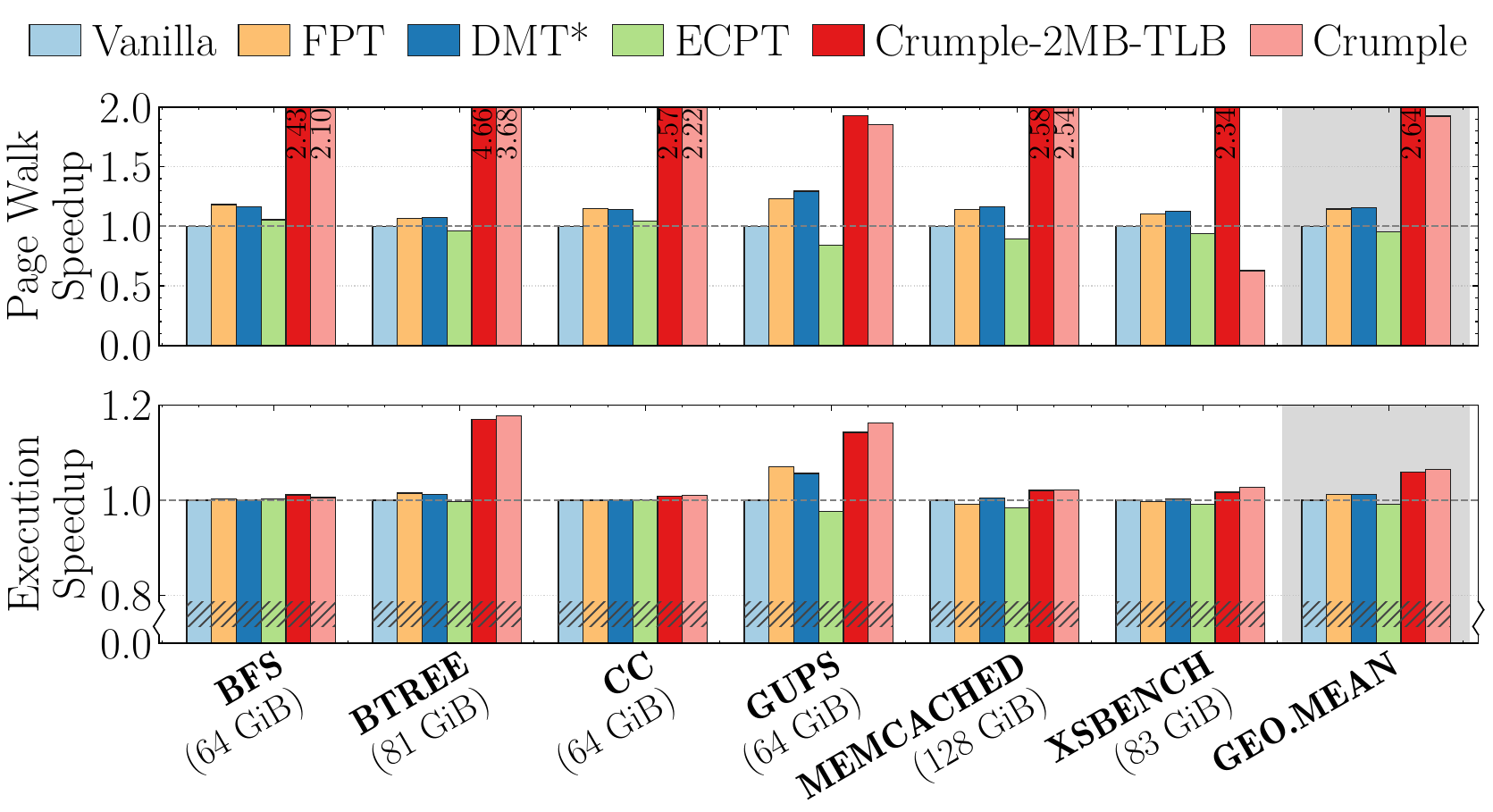}
    \caption{Page-walk speedup (top) and execution speedup (bottom) relative to Vanilla with THP.}
    \label{fig:thp-walk-speedup}
\end{figure}

With huge pages serving nearly all page walks (at least \BaselineTHPExBtreeHugeWalkFracMin{} across \PaperSystem and Vanilla\footnote{Except Vanilla BTree (\BaselineTHPBtreeHugeWalkFrac{} due to 2\,MiB TCMalloc span subrelease).}), Figure~\ref{fig:thp-walk-speedup} (bottom) shows that the baselines exhibit little improvement over Vanilla, whereas \PaperSystem achieves a \TPTHPExecutionSpeedupGeoMean{} execution speedup.
Because \PaperSystem uses a different huge-page size, this speedup reflects both an increased TLB hit rate (performing only \TPTHPWalkCountRatioGeoMean{} of Vanilla walks) and improved page-walk latency (\TPTHPWalkSpeedupGeoMean{} mean speedup).
We therefore evaluate \TPTwoMB, which caches 2\,MiB TLB entries to match Vanilla's TLB reach, yielding a matching mean walk count (\TPTwoMBTHPWalkCountRatioGeoMean{} of Vanilla walks).
\TPTwoMB still achieves a \TPTwoMBTHPExecutionSpeedupGeoMean{} execution speedup due to its \TPTwoMBTHPWalkSpeedupGeoMean{} page-walk speedup in Figure~\ref{fig:thp-walk-speedup} (top), driven by denser L2 page tables and a \TPTwoMBTHPLeafPWCHitRateImprovAvg{} higher Unified L3 \PWC{} hit rate (\TPTwoMBTHPLeafPWCHitRateAvg{} vs.\ \BaselineTHPLeafPWCHitRateAvg).
On XSBench, the 8\,MiB TLB filters out most warm misses (\TPTHPXsbenchWalkCountRatio{} of Vanilla walks), leaving cold misses that reduce \PaperSystem's per-walk average speedup, whereas this does not occur with \TPTwoMB, which achieves a \TPTwoMBTHPXsbenchWalkSpeedup{} speedup.

Figure~\ref{fig:thp-walk-speedup} reflects scenarios where nearly all THP allocations are satisfied.
However, long-running systems suffer from fragmentation, where a single non-migratable 4\,KiB page can block a full huge-page allocation for both Linux and \PaperSystem (\S\ref{subsec:OS_pool}).
Re-running these THP workloads with 10\% of memory randomly pinned as 4\,KiB pages and compaction disabled keeps \PaperSystem's THP coverage within \TPFragTHPMappedCovAbsDiffRange{} of Vanilla, but still leads to a \TPFragTHPExecutionSpeedupGeoMean{} mean execution speedup for both \PaperSystem and \TPTwoMB (see \S\ref{app_subsec:thp-fragmentation} for more details).

\subsection{Fork Overhead}
\label{subsec:fork-overhead}

\PaperSystem changes the kernel operations for page-table allocation, memory sharing, and metadata bookkeeping during \texttt{fork}.
We measure this overhead using a microbenchmark where a parent allocates 0--16\,GiB and calls \texttt{fork} before the child immediately exits (averaged over five runs).
We report the parent's \emph{kernel instruction count}, since process creation and page-table setup execute in the parent's context during \texttt{fork}~\cite{linux_fork,linux_kernel_hacking}.

\begin{figure}[!htbp]
    \centering
    \includegraphics[width=\columnwidth]{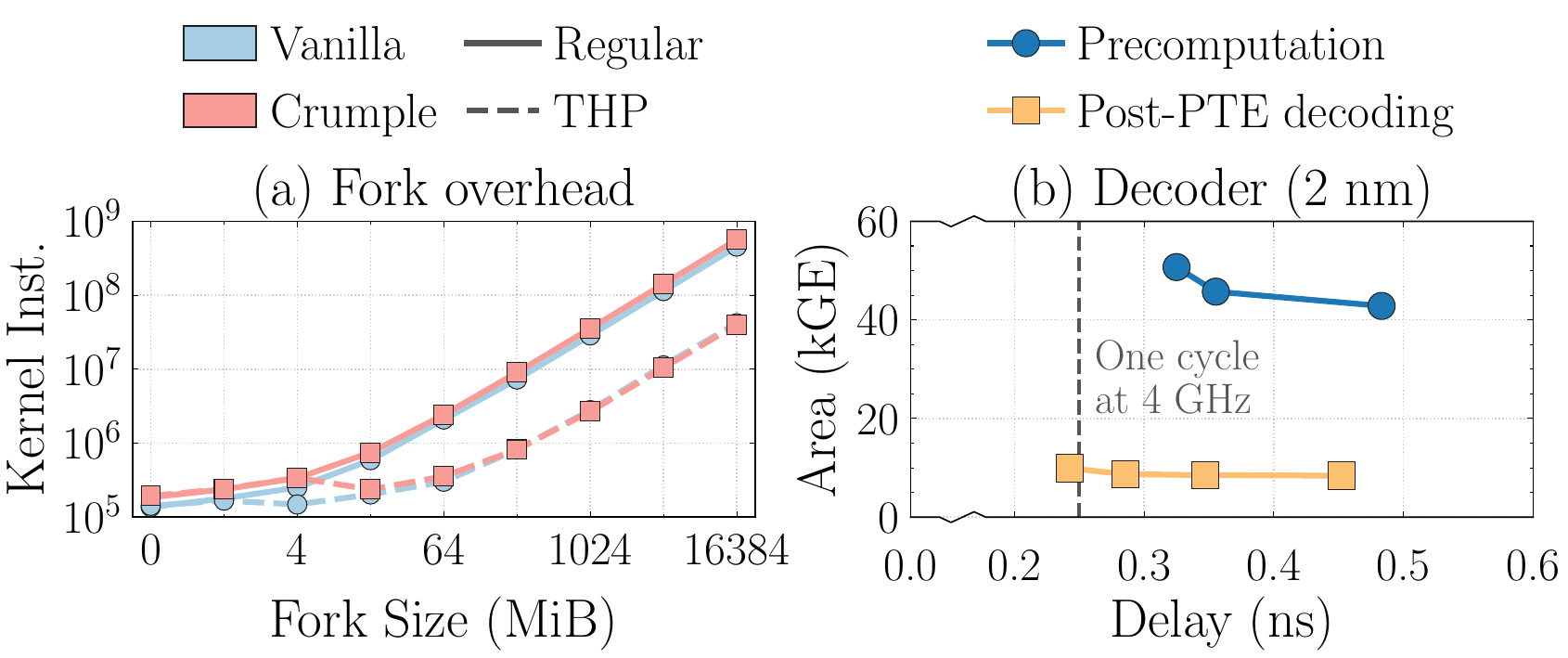}
    \caption{
    (a) Parent kernel instruction count during \texttt{fork}.
    (b) Standard-cell area versus delay for \PaperSystem precomputation and PTE-dependent decoding using GT2N.
    }
    \label{fig:fork-hardware}
\end{figure}

In Figure~\ref{fig:fork-hardware}(a), for regular pages, our prototype executes \TPForkInstructionRatioRegularGeoMean{} as many kernel instructions as Vanilla (geometric mean across fork sizes).
On THP, \PaperSystem requires less work than Vanilla at larger sizes, executing \TPForkInstructionRatioTHPAtSixteenGiB{} as many instructions at 16\,GiB because 8\,MiB entries require fewer page-table updates.
At 4\,MiB, however, \PaperSystem cannot use THP because the forked working set is smaller than its 8\,MiB huge-page size, falling back to regular pages while Vanilla uses 2\,MiB huge pages.
Overall, our Linux prototype incurs comparable \texttt{fork} overhead to Vanilla with both regular and huge pages.

\subsection{Hardware Evaluation}
\label{subsec:hardware-evaluation}

We implement the \PaperSystem decoder for regular and huge pages in SystemVerilog~\cite{DBLP:conf/asplos/GosakanHKMMSTWB23,DBLP:conf/uss/SaileshwarQ21}.
Since the hashes used for TP decoding can be computed before the \TinyPTE arrives, the decoder is organized into two stages: \emph{precomputation} hashes virtual-address prefixes for supported page-table levels across valid entries in the four-entry \LUT alongside TLB lookups, and \emph{PTE-dependent decoding} performs candidate-bin selection, slot indexing, and validity checks after the \TinyPTE arrives.
We synthesize, place, and route both stages using Yosys~\cite{Yosys} and OpenROAD~\cite{DBLP:conf/dac/AjayiCFHHKKLMNP19} in the GT2N 2-nm technology~\cite{DBLP:conf/iscas/JangKSRSMCRN26}, reporting standard-cell area in thousands of equivalent two-input NAND gates (kGE) and routed delay (\S\ref{app_subsec:decode-sensitivity}).

Figure~\ref{fig:fork-hardware}(b) shows the area-delay tradeoffs.
At their lowest-delay points, precomputation takes \TPPrecomputeFastestLatency\ (\TPPrecomputeFastestArea) and PTE-dependent decoding takes \TPPostcomputeFastestLatency\ (\TPPostcomputeFastestArea).
At \TPMaxFreq, precomputation fits within two cycles and is hidden alongside the multi-cycle L2 TLB lookup~\cite{chasapis2025instruction}.
PTE-dependent decoding fits within one cycle (\TPPostcomputeFastestSlack\ margin), adding one critical-path cycle per walked level.
Even at two cycles per walked level, \PaperSystem's execution speedups hold consistently across all experiments (\S\ref{app_subsec:decode-sensitivity}).

\section{Discussion}
\label{sec:discussion}

\subsection{Composability and Extensions}
\label{subsec:extensions}

The broader idea of compressing translation entries is largely orthogonal to much prior work because it targets per-entry cost rather than miss frequency or walk depth.
For example, \ECPT and \DMT could compress L1 PTEs, and \FPT could compress entries in its retained levels, likely bringing the performance benefits of \PaperSystem to these systems.
Similarly, \PaperSystem could easily compose with Mosaic Pages~\cite{DBLP:conf/asplos/GosakanHKMMSTWB23,DBLP:journals/micro/HanGKMMSTWBBCFGJKP24}, since both use TP allocation.
We therefore view PTE compression as a composable optimization, with \PaperSystem as one concrete realization for radix page tables.

\mypara{Mapping Types.}
The current prototype compresses private anonymous pages and same-VA inherited shared anonymous mappings.
As future extensions, the kernel could partition user virtual addresses across the range-filter boundary (\S\ref{subsec:OS_range_filter}) to avoid double walks on uncompressed mappings.
Applications could also request a kernel sharing token via a dedicated system call or flag, letting cooperating processes share compressed file-backed or cross-process mappings through the \LUT{}.
Adding a virtual-address \defn{offset} to \LUT{} entries would further recover keys across differing virtual addresses, supporting shared libraries and relocated mappings.

\mypara{Virtualization.}
\PaperSystem can extend to virtualized systems most directly at the host page table (e.g., EPT or NPT~\cite{IntelManual2025,AmdManual2026}), where the hypervisor controls physical placement and can key allocations by VM identifier in place of the \PID{} to accelerate 2D nested walks transparently to guest OSes.
Guest OSes can also use \PaperSystem{} by duplicating its control and \LUT{} registers across guest and host contexts (analogous to \texttt{CR3} and \texttt{EPTP}~\cite{IntelManual2025}), shrinking guest page-table footprint and nested-walk traffic, though guest 4\,KiB hashing spreads adjacent virtual pages across different host EPT entries.

\subsection{Tradeoffs and Limitations}
\label{subsec:limitations}

Compressing a 40-bit PFN into an 8-bit tiny pointer frees 32 bits per entry, opening a tradeoff between hardware cache density and in-table metadata capacity.
Our 2\,B \TinyPTE maximizes walk density, leaving an 8-bit metadata budget that constrains OS-dependent control-bit combinations and \texttt{LUT-IDX} width (alongside \LUT register area).
To support richer metadata at 2\,B or smaller, control and \texttt{LUT-IDX} bits could be shared across several contiguous \TinyPTEs, amortizing bit cost while trading off the granularity of permissions and page metadata (as well as CoW and swap).
Conversely, wider \TinyPTEs (e.g., 4\,B for $2\times$ density, or 8\,B) trade cache density for abundant inline metadata bits, letting the OS embed hot state (such as CoW ownership, reclaim timestamps, or VMA attributes) directly in PTEs to bypass costly auxiliary kernel lookups during faults, \texttt{fork}, and reclaim.

\section{Conclusion}
\label{sec:conclusion}

\PaperSystem opens a new direction for improving address-translation latency through compressed PTEs.
This improves cache density while preserving conventional walk semantics with modest hardware support.
Our results show that this approach reduces page-walk latency, improves performance, lowers page-table memory footprint, and supports important OS functionality.

\clearpage
\appendix
\twocolumn[
\begin{center}
    \Huge \textbf{Supplementary Materials}
\end{center}
\vspace{1em}
]
\renewcommand{\thefigure}{SM\arabic{figure}}
\setcounter{figure}{0}
\renewcommand{\thesection}{SM}

\section{Additional Design and Evaluation Details}
\label{app_sec:eval}

This appendix first presents extended main-evaluation details: workload configurations, EMT cycle accounting, L2-start lookup sensitivity, and per-workload breakdowns of primary-table coverage, cache locality, walk latency, and memory footprint.
It then covers allocator and hardware studies, including TP-length churn sensitivity and bin-aware reclaim, THP behavior under fragmentation, strided-pool concurrency and allocation throughput, and decoder synthesis and latency sensitivity.

\begin{table}[!htbp]
    \centering
    \caption{Evaluated Workloads}
    \label{app_tab:eval-workloads}

    \begin{subtable}{\columnwidth}
        \centering
        \caption{\textbf{Single-Process Workloads}}
        \label{app_tab:eval-workloads-osv}
        \small
        \begin{tabular}{@{}>{\raggedright\arraybackslash}m{0.23\columnwidth}m{0.59\columnwidth}>{\centering\arraybackslash}m{0.1\columnwidth}@{}}
            \toprule
            \textbf{Workload} & \textbf{Description and Configuration} & \textbf{Size} \\
            \midrule
                GraphBIG~\cite{DBLP:conf/sc/NaiXTKL15} &
                Graph-processing algorithms.\newline
                LDBC-SNB dataset~\cite{DBLP:conf/sigmod/ErlingALCGPPB15}, scale factor 300. & \textasciitilde 16\,GiB \\
                \midrule
                BTree~\cite{Btree2018} &
                B+ tree index-lookup workload.\newline
                90M-key preload, 10M lookups. & 10\,GiB \\
                \midrule
                XSBench~\cite{XSBench2014} &
                Monte Carlo cross-section proxy.\newline
                40K gridpoints/nuclide, 500K histories. & 20\,GiB \\
                \midrule
                GUPS~\cite{GUPS2005} &
                Synthetic random-access benchmark.\newline
                Standard RandomAccess configuration. & 16\,GiB \\
                \midrule
                Canneal~\cite{DBLP:conf/IEEEpact/BieniaKSL08} &
                Chip-routing annealing kernel.\newline
                5M elems, 150K swaps/step, T0=2K. & 13\,GiB \\
                \midrule
                Memcached~\cite{Memcached2004} &
                In-memory key-value cache workload.\newline
                20M 1\,KiB records, lookup requests. & 22\,GiB \\
            \bottomrule
        \end{tabular}
    \end{subtable}

    \vspace{1em}

    \begin{subtable}{\columnwidth}
        \centering
        \caption{\textbf{Multi-Process Workloads}}
        \label{app_tab:eval-workloads-linux}
        \small
        \begin{tabular}{@{}>{\raggedright\arraybackslash}m{0.23\columnwidth}m{0.59\columnwidth}>{\centering\arraybackslash}m{0.1\columnwidth}@{}}
            \toprule
            \textbf{Workload} & \textbf{Description and Configuration} &\textbf{Size} \\
            \midrule
            Redis~\cite{redis} &
            Key-value store with \texttt{fork} snapshot.\newline
            32M 256\,B records, child \texttt{bgsave}. & 10\,GiB \\
            \midrule
            PostgreSQL~\cite{postgres} &
            Database with shared buffer pool.\newline
            20M records, 20M lookups, 32\,GiB buffer. & 14\,GiB \\
            \midrule
            Memcached~\cite{Memcached2004} &
            Shared-memory key-value cache.\newline
            20M 1\,KiB records, 2 forked readers. & 22\,GiB \\
            \midrule
            GraphBIG~\cite{DBLP:conf/sc/NaiXTKL15} & Graph-processing algorithms with multiple worker processes on shared memory. & \textasciitilde 22\,GiB \\
            \bottomrule
        \end{tabular}
    \end{subtable}
\end{table}
\subsection{Workload Configuration Details}
\label{app_subsec:workload_details}
Table~\ref{app_tab:eval-workloads} reports the complete workload setup used in \S\ref{sec:evaluation}.
For each workload, we list the benchmark source, key configuration parameters, and effective dataset size.

\subsection{EMT Cycle-Accounting Model}
\label{app_subsec:emt-cycle-model}

We use \EMT's publicly available cycle-accounting model directly~\cite{DBLP:conf/osdi/Chai00WCS00TX25} and summarize its mechanics below.
\EMT replays full-system user and kernel instruction and memory streams through the configured TLBs, PWCs, and cache hierarchy (Table~\ref{tab:exp-env}).
The model estimates total execution cycles as
$C_{\mathrm{total}} = C_{\mathrm{exec}} + C_{\mathrm{TLB}} + C_{\mathrm{walk}} + C_{\mathrm{data}}$:
(1) $C_{\mathrm{exec}}$ charges $0.5$ cycles per non-memory instruction, approximating a 2-IPC superscalar baseline with load/store execution hidden under memory accesses;
(2) $C_{\mathrm{TLB}}$ charges $1$ cycle per TLB lookup on data accesses and instruction-fetch-buffer misses;
(3) $C_{\mathrm{walk}}$ accumulates per-walk PWC, cache, memory, and address-calculation latencies (\S\ref{subsec:methodology}); and
(4) $C_{\mathrm{data}}$ accumulates cache and DRAM latencies for data accesses and instruction fetches, divided by a fixed memory-level parallelism (MLP) factor of $8$.

Unlike ordinary data accesses, accesses to successive page-table levels within a walk are dependent, since each PTE supplies the address of the next level.
Accordingly, \EMT accumulates these latencies sequentially within each walk, without applying the MLP divisor.
The model sums the resulting per-walk costs but does not explicitly account for overlap between independent page walks or between page walks and other execution.

This methodology captures important system-level effects, including design-specific kernel execution, realistic page-table layouts, and competition for cache capacity between PTEs and application data.
It enables full-system evaluation at 10--160\,GiB working-set scales while remaining computationally tractable.
To achieve this scalability, \EMT approximates instruction throughput and memory-level parallelism using fixed parameters rather than explicitly modeling out-of-order execution, dynamic instruction dependencies, branch prediction, prefetching, or memory-controller queuing.
We report modeled execution speedup as $S_d = C_{\mathrm{Vanilla}} / C_d$, where $C_d$ includes user- and kernel-space execution during the measurement window.
Applying the same timing parameters across designs provides a consistent comparison of their modeled execution costs, including differences in page-walk latency, cache behavior, and kernel overhead.
These estimates do not directly measure elapsed execution time on a physical processor implementing \PaperSystem.

\subsection{Translation Lookups Starting at L2}
\label{app_subsec:mmu-to-l2}

\begin{figure*}[!htbp]
    \centering
    \includegraphics[width=\textwidth]{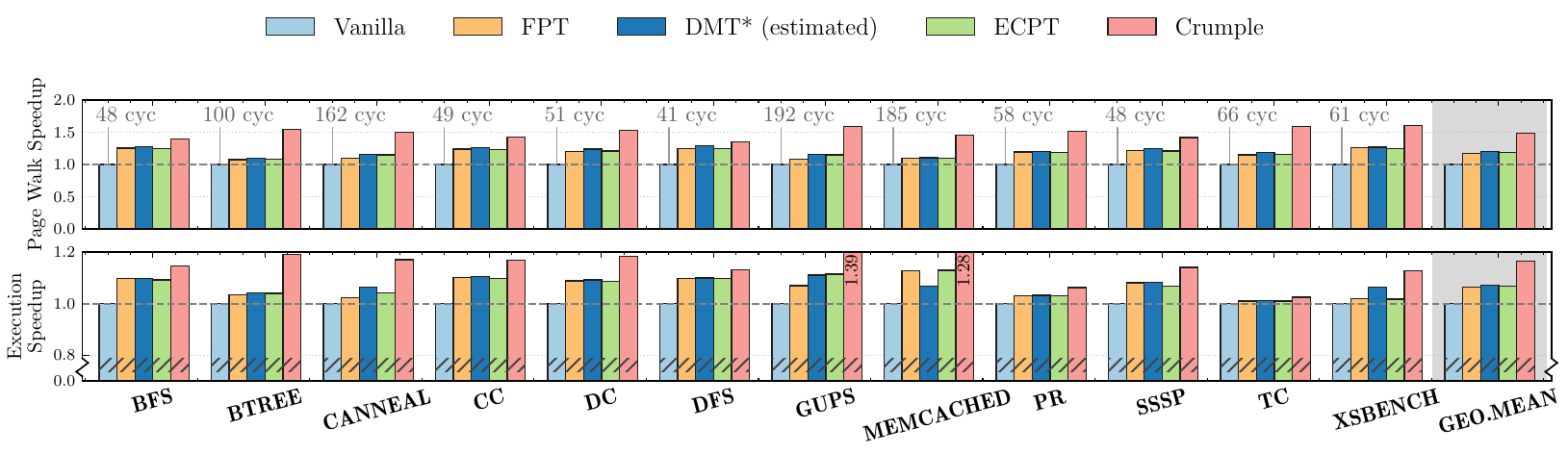}
    \caption{Page-walk speedup (top) and execution speedup (bottom) when translation lookups begin at the L2 data cache, normalized to Vanilla under the same configuration.
    \DMTeval is estimated using the methodology in \S\ref{subsec:methodology}.}
    \label{app_fig:mmu-to-l2}
\end{figure*}

Figure~\ref{app_fig:mmu-to-l2} reports page-walk and execution speedups for the single-process workloads with 4\,KiB pages when translation lookups begin at the L2 data cache instead of the L1 data cache.
All speedups are normalized to Vanilla under the same L2-start configuration.
In this configuration, \ECPT improves both page-walk and execution performance across all evaluated workloads, supporting the cache-pressure explanation for its regression in \S\ref{subsec:latency}.
\PaperSystem shows a similar performance improvement over all baselines under this configuration, achieving geometric-mean page-walk and execution speedups of \TPLTwoStartWalkSpeedupGeoMean{} and \TPLTwoStartExecutionSpeedupGeoMean{}, compared with \FPTLTwoStartExecutionSpeedupGeoMean{}--\DMTLTwoStartExecutionSpeedupGeoMean{} execution speedup across \FPT, \ECPT, and \DMTeval.

\subsection{Primary Table Walk Fraction}
\label{app_subsec:primary_fraction}

Table~\ref{tab:primary-table-access-ratio} reports the fraction of page-table walks served by the primary \PaperSystem table during the measurement window for each single-process workload tested in \S\ref{subsec:latency}.
Across all workloads, the primary table serves the majority of walks, with a median of \TPPrimaryTableAccessRatioMed{} and \TPPrimaryTableAccessRatioMinWorkload{} at \TPPrimaryTableAccessRatioMin.
\begin{table}[!htbp]
    \centering
    \caption{Primary Table Walk Fraction by Workload}
    \label{tab:primary-table-access-ratio}
    \small
    \begin{tabular}{@{}lc@{\hspace{0.6em}}|@{\hspace{0.6em}}lc@{}}
        \toprule
        \textbf{Workload} & \textbf{\TP \%} & \textbf{Workload} & \textbf{\TP \%} \\
        \midrule
        BFS & 99.98\% & GUPS & 99.99\% \\
        BTree & 99.95\% & Memcached & 99.99\% \\
        Canneal & 99.84\% & PR & 99.94\% \\
        CC & 99.99\% & SSSP & 99.97\% \\
        DC & 99.99\% & TC & 99.25\% \\
        DFS & 99.98\% & XSBench & 99.92\% \\
        \bottomrule
    \end{tabular}
\end{table}

\begin{figure*}[!tp]
    \centering
    \includegraphics[width=\textwidth]{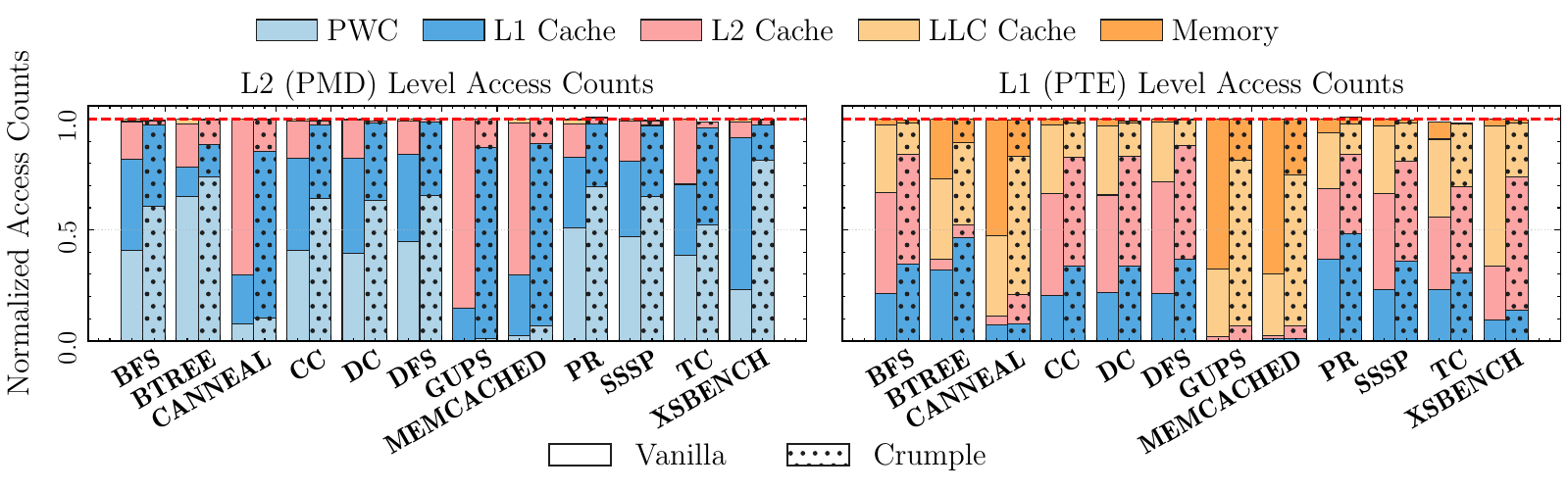}
    \caption{Cache locality of L1 and L2 page-table entries. Access counts are normalized to Vanilla by page-table level. 
    }
    \label{app_fig:access-counts-ratio}
\end{figure*}
\subsection{Locality and Latency Breakdowns}

\begin{figure*}[!htbp]
    \centering
    \includegraphics[width=\textwidth]{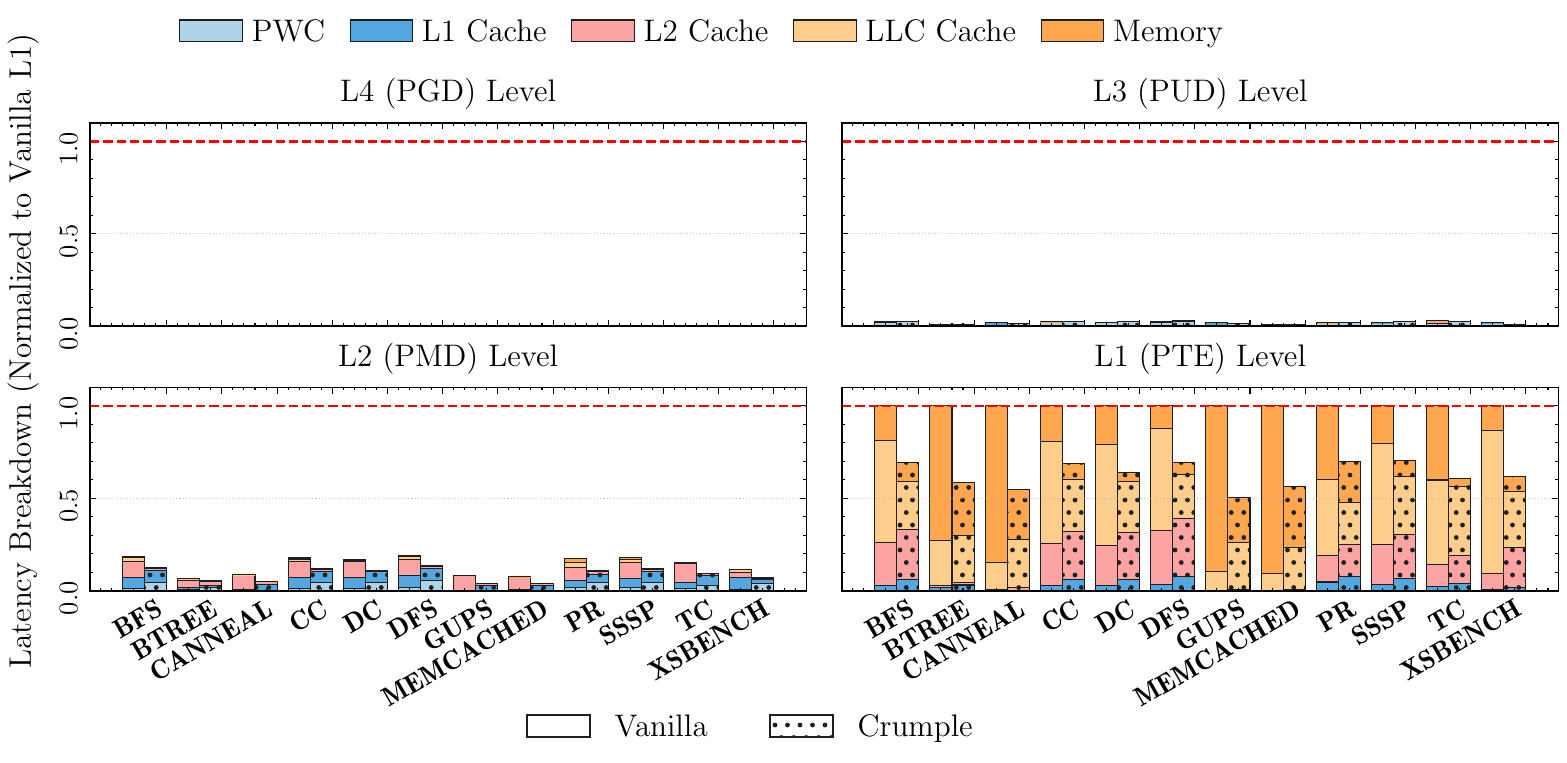}
    \caption{Latency breakdown of page-table levels, normalized to Vanilla L1 level total access latency.
    }
    \label{app_fig:latency-normalized-stack}
\end{figure*}

Figures~\ref{app_fig:access-counts-ratio} and~\ref{app_fig:latency-normalized-stack} present the full set of the cache-locality and latency breakdowns shown for selected workloads in Figure~\ref{fig:access_latency_breakdown_combined}.
The latency breakdown highlights the disproportionate impact of \PaperSystem's fewer slow-path accesses: even infrequent memory accesses dominate page-walk latency.
L4 latency is near zero across all workloads because accesses to this level are rare and well served by low-latency caches.

\subsection{\PaperSystem Memory Footprint}
\begin{figure}[!htb]
    \centering
    \includegraphics[width=\columnwidth]{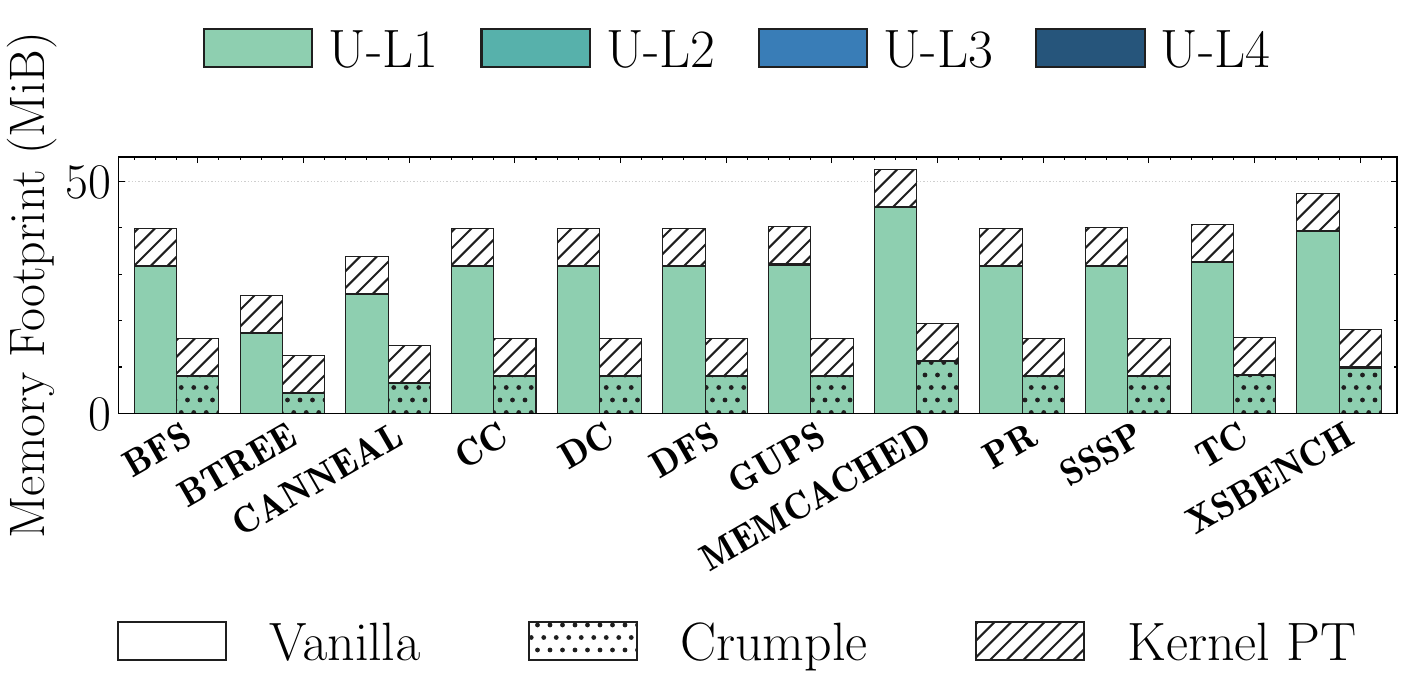}
    \caption{Memory footprint of page tables for single-process workloads on Linux. User-space levels (U-L1 to U-L4) are shown separately, along with the kernel page-table footprint.}
    \label{app_fig:memory-consumption}
\end{figure}

Section~\ref{subsec:memory} summarizes the memory-footprint reduction with \PaperSystem.
Figure~\ref{app_fig:memory-consumption} shows the page-table memory footprint for each of our evaluated workloads on Linux.
Beyond Linux's existing per-frame \texttt{struct page} state, \PaperSystem's strided pool metadata (per-bin spinlocks and slot bitmaps plus Huge-Bin row counters, \S\ref{app_subsec:pool-concurrency}) adds less than 0.2\,B per 4\,KiB pool frame, compared with 6\,B saved per mapped 4\,KiB leaf PTE.

\subsection{TP Length Sensitivity and Bin-Aware Reclaim}
\label{app_subsec:tp-length-sensitivity}

The \TP length $L$ determines both bin capacity ($M = 2^{L-1}-1$ entries) and the control-bit budget per \TinyPTE ($16 - L$ bits in our 16-bit format).
Larger $L$ increases associativity and improves robustness under allocation churn, but leaves fewer bits for translation metadata and OS features~(\S\ref{sec:Design}).

We evaluate this tradeoff with an allocator microbenchmark on a fixed \TP pool of $2^{22}$ slots, representing a 16\,GiB memory size.
For each $L$, the benchmark first fills the pool to a target utilization, then runs interleaved allocate-and-free operations.
We define churn as total allocate-and-free operations per pool slot (ops/slot).
For each $(L,\text{churn})$ setting, we report the maximum utilization that completes without allocation failure, averaged over 5 runs.
In a running system, lower utilization tolerance under churn means more frequent bin saturation during page allocation and free activity.

\begin{figure}[!htb]
    \centering
    \includegraphics[width=\columnwidth]{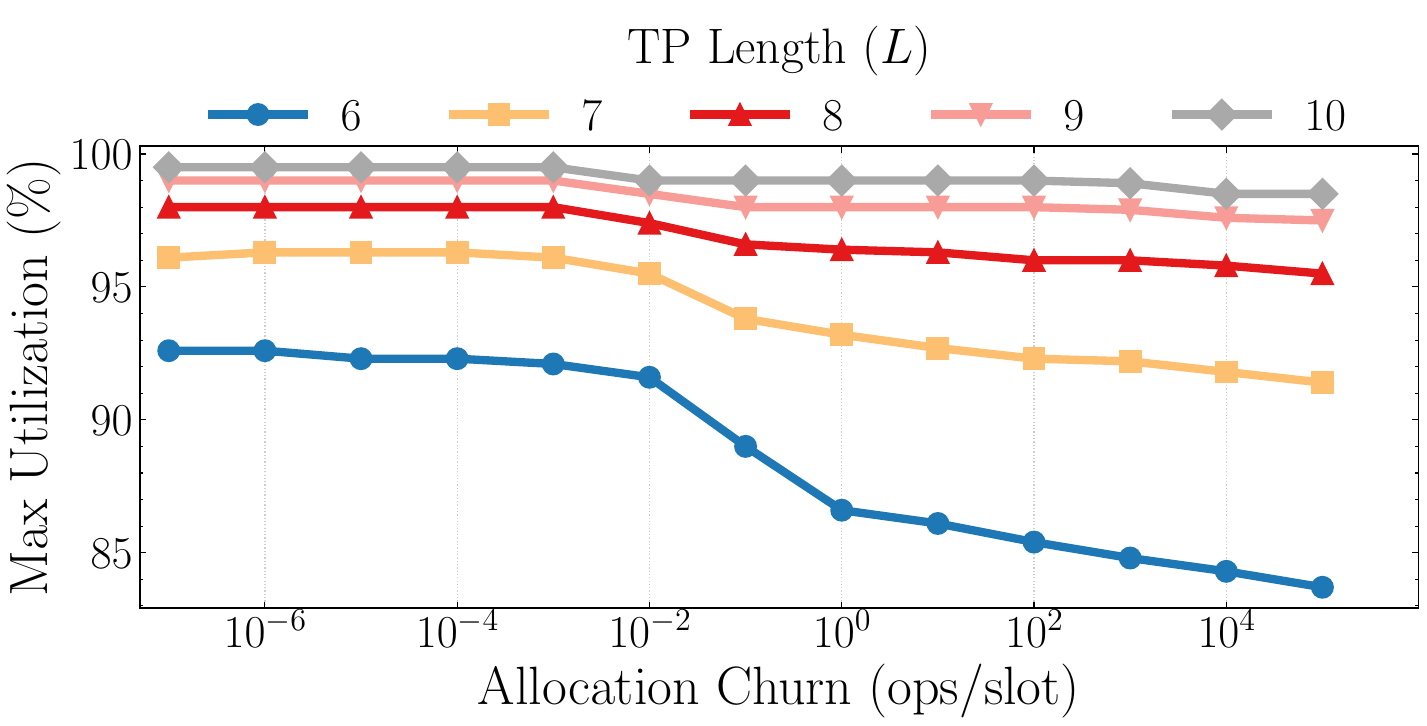}
    \caption{Maximum pool utilization sustainable without allocation failure as a function of TP length ($L$) and allocation churn (ops/slot). Each point is the average of 5 runs. Higher is better.}
    \label{app_fig:tp-length-sensitivity}
\end{figure}

Figure~\ref{app_fig:tp-length-sensitivity} shows that smaller $L$ values degrade more under high churn. 
At $L=6$ (bin size 31), utilization drops to \TPLFSixMinUtil\ at the highest churn level. 
In contrast, $L=8$ (bin size 127, our chosen configuration) sustains \TPLFEightUtilRange\ across the tested churn range. 
These thresholds are conservative: the benchmark requires zero allocation failures, whereas in practice \PaperSystem handles occasional failures through the fallback table (\S\ref{sec:OS_functionality}).
Increasing $L$ beyond 8 yields limited benefit: $L=9$ and $L=10$ improve peak utilization by only \TPLFAboveEightGain, while each additional TP bit reduces the control-bit budget by one. 
We therefore select $L=8$ as the operating point that balances allocator robustness and metadata capacity.

When memory pressure pushes the pool to capacity and neither candidate bin has a free slot (\S\ref{subsec:OS_pool}), standard global LRU may evict a page from an unrelated bin without freeing a usable slot, whereas naively evicting the oldest page within the two candidate bins can evict a globally hot page.
To avoid both pitfalls without extra PTE bits or \texttt{struct page} growth, \PaperSystem can adopt Horizon LRU~\cite{DBLP:conf/asplos/GosakanHKMMSTWB23,DBLP:journals/talg/BenderBCFJKKMPTVW25}.
Analogous to Linux MGLRU's \texttt{Accessed}-bit aging, the OS updates a per-frame access timestamp in \texttt{struct page}'s existing reclaim field (replacing global LRU list links) alongside a single global \emph{horizon} timestamp marking the newest evicted access time.
Pages last accessed before the horizon remain resident as \emph{ghost pages} that avoid faults if re-referenced, while the allocator treats their slots as free and evicts a ghost page lazily only when a candidate bin needs its slot.
When neither candidate bin has a free or ghost slot, \PaperSystem falls back to the secondary table below the memory-pressure threshold instead of evicting warm pages, and advances the horizon only under genuine memory pressure so targeted bin reclaim stays competitive with global LRU.

In a unified pool spanning physical memory, keyed \TP and unkeyed allocations (e.g., fallback mappings and page cache) can share the same strided bins with one allocator owner per physical slot.
Unkeyed 4\,KiB allocations supply a random key to the same bottom-up \TP allocator, updating the same per-bin bitmaps and row counters (\S\ref{app_subsec:pool-concurrency}), while fallback-mapped pages (including pages originally placed via \TP) remain accounted for in place.
Reclaiming or unmapping such a page returns its slot directly to the corresponding bin via $O(1)$ PFN arithmetic, requiring no extra per-frame ownership metadata.

\subsection{THP Allocation Under Churn and Fragmentation}
\label{app_subsec:thp-fragmentation}

\begin{table}[!htbp]
    \centering
    \caption{\PaperSystem THP Satisfaction Rate Under Mixed-Size Churn}
    \label{app_tab:mixed-churn-thp}
    \small
    \begin{tabular}{@{}rcccc@{}}
        \toprule
        & \multicolumn{4}{c}{\textbf{Allocation Churn (ops/slot)}} \\
        \cmidrule(l){2-5}
        \textbf{Pool Fill} & \textbf{0.01} & \textbf{1} & \textbf{10} & \textbf{100} \\
        \midrule
        50\% & \TPMixedChurnTHPSuccessFiftyAtPointZeroOne & \TPMixedChurnTHPSuccessFiftyAtOne & \TPMixedChurnTHPSuccessFiftyAtTen & \TPMixedChurnTHPSuccessFiftyAtHundred \\
        75\% & \TPMixedChurnTHPSuccessSeventyFiveAtPointZeroOne & \TPMixedChurnTHPSuccessSeventyFiveAtOne & \TPMixedChurnTHPSuccessSeventyFiveAtTen & \TPMixedChurnTHPSuccessSeventyFiveAtHundred \\
        90\% & \TPMixedChurnTHPSuccessNinetyAtPointZeroOne & \TPMixedChurnTHPSuccessNinetyAtOne & \TPMixedChurnTHPSuccessNinetyAtTen & \TPMixedChurnTHPSuccessNinetyAtHundred \\
        95\% & \TPMixedChurnTHPSuccessNinetyFiveAtPointZeroOne & \TPMixedChurnTHPSuccessNinetyFiveAtOne & \TPMixedChurnTHPSuccessNinetyFiveAtTen & \TPMixedChurnTHPSuccessNinetyFiveAtHundred \\
        \bottomrule
    \end{tabular}
\end{table}

This section evaluates \PaperSystem under fragmented conditions, covering both THP allocation capability and the THP workload results summarized in \S\ref{subsec:thp}.
First, we stress-test a \TPMixedChurnPoolMiB{} Linux pool (\TPMixedChurnPoolSlots{} 4\,KiB slots) by churning both huge and regular pages with compaction disabled.
After filling the pool to a target utilization, the benchmark runs between \TPMixedChurnMinPageReps{} and \TPMixedChurnMaxPageReps{}
interleaved 4\,KiB-equivalent page replacements ($0.01$--$\TPMixedChurnMaxOps$ ops/slot, splitting churned volume evenly between 8\,MiB THP and 4\,KiB pages) across 5 runs.
Table~\ref{app_tab:mixed-churn-thp} reports the resulting 8\,MiB THP satisfaction rates across pool utilizations and churn levels.
Across 50\%--90\% pool fill, covering typical datacenter live-memory utilizations~\cite{DBLP:conf/eurosys/TirmaziBDHQHHW20,DBLP:conf/asplos/WeinerASWSSHTJS22} and standard 90\% huge-page stress targets~\cite{DBLP:conf/asplos/PanwarPG18}, THP satisfaction remains stable through $\TPMixedChurnMaxOps$ ops/slot, reaching \TPMixedChurnTHPSuccessFiftyAtHundred{} at 50\%--75\% fill and \TPMixedChurnTHPSuccessNinetyAtHundred{} at 90\% fill.
At 95\% fill with allocation-failure compaction and background collapse disabled, satisfaction decreases to \TPMixedChurnTHPSuccessNinetyFiveAtHundred{} at $\TPMixedChurnMaxOps$ ops/slot because tight free headroom forces 4\,KiB allocations into vacated upper rows, blocking whole 8\,MiB rows.
Thus, \PaperSystem's strided pool sustains 8\,MiB THP allocations across practical utilizations without compaction and falls back gracefully to compressed 4\,KiB \TinyPTEs{} in the primary table near capacity.

\begin{figure}[!htb]
    \centering
    \includegraphics[width=\columnwidth]{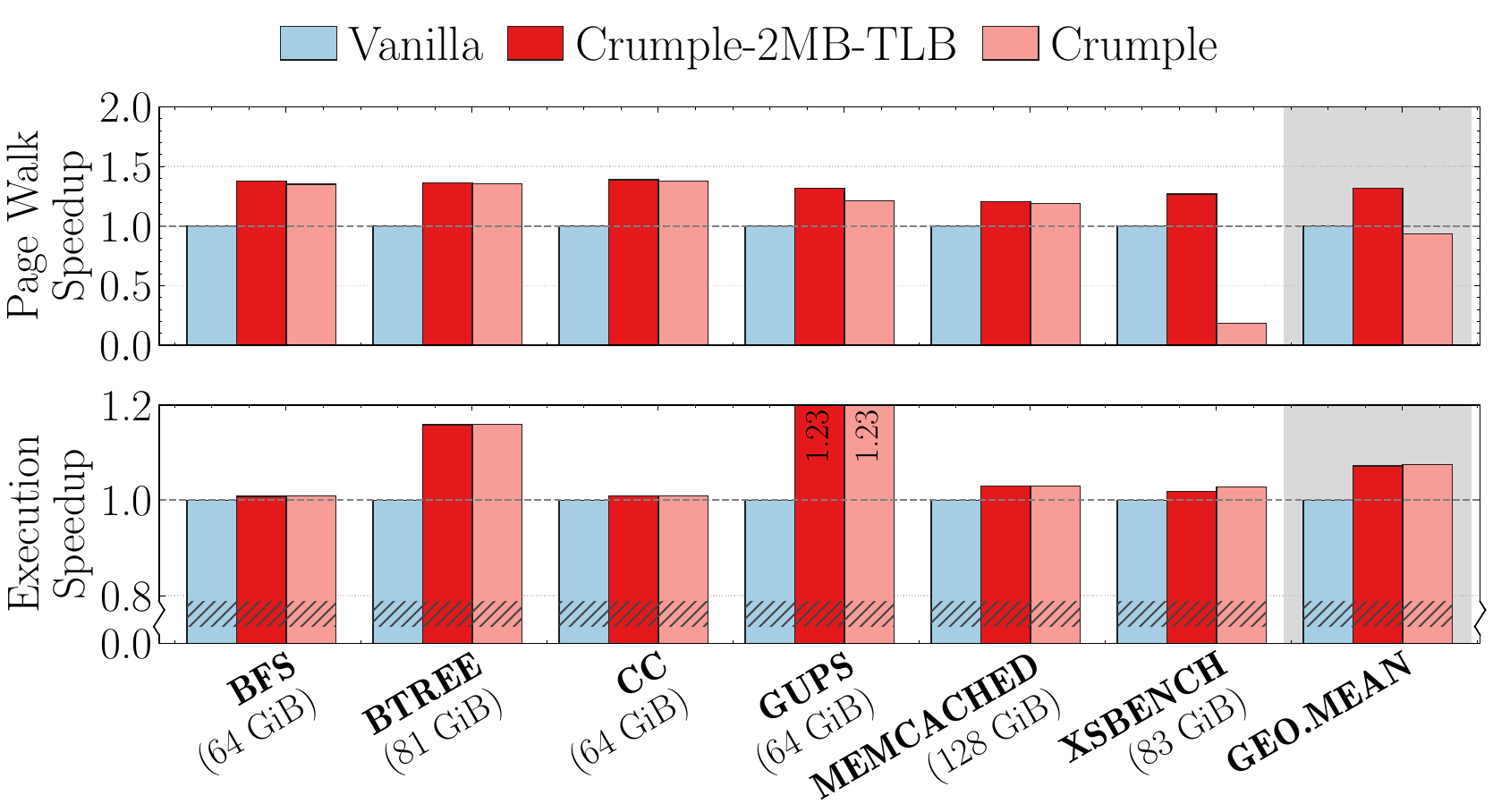}
    \caption{Page-walk speedup (top) and execution speedup (bottom) relative to Vanilla with THP on a fragmented memory pool.}
    \label{app_fig:thp-fragmented}
\end{figure}

Figure~\ref{app_fig:thp-fragmented} evaluates the THP workloads from \S\ref{subsec:thp} on a fragmented 160\,GiB memory pool, with background compaction and collapse daemons disabled.
A helper program first fills 90\% of the budget and retains 10\% as randomly selected unmovable 4\,KiB pages before the workloads run.
In this fragmented setup, \PaperSystem closely matches Vanilla's THP coverage across workloads (\TPFragTHPMappedCovRange{} vs.\ \BaselineFragTHPMappedCovRange{}, within \TPFragTHPMappedCovAbsDiffRange{}).
\TPTwoMB{} still achieves a \TPTwoMBFragTHPWalkSpeedupGeoMean{} mean page-walk speedup (\TPTwoMBFragTHPWalkSpeedupRange), and both \PaperSystem and \TPTwoMB{} achieve a \TPFragTHPExecutionSpeedupGeoMean{} mean execution speedup (\TPFragTHPExecutionSpeedupRange), with at least \TPFragTHPPrimaryWalkMin{} of user-space walks served by the primary table.
As in \S\ref{subsec:thp}, most XSBench accesses still hit huge pages, so 8\,MiB TLB filtering eliminates \TPFragTHPXsbenchWalkReduction{} of walks and leaves mostly cold misses (\TPFragTHPXsbenchWalkSpeedup{} per-walk, \TPFragTHPXsbenchExecutionSpeedup{} execution speedup).

\subsection{Strided Pool Concurrency and Allocation Throughput}
\label{app_subsec:pool-concurrency}

This section details the strided pool's concurrency protocol summarized in \S\ref{subsec:OS_pool} and evaluates its multicore allocation throughput.

\begin{figure}[!htb]
    \centering
    \includegraphics[width=\columnwidth]{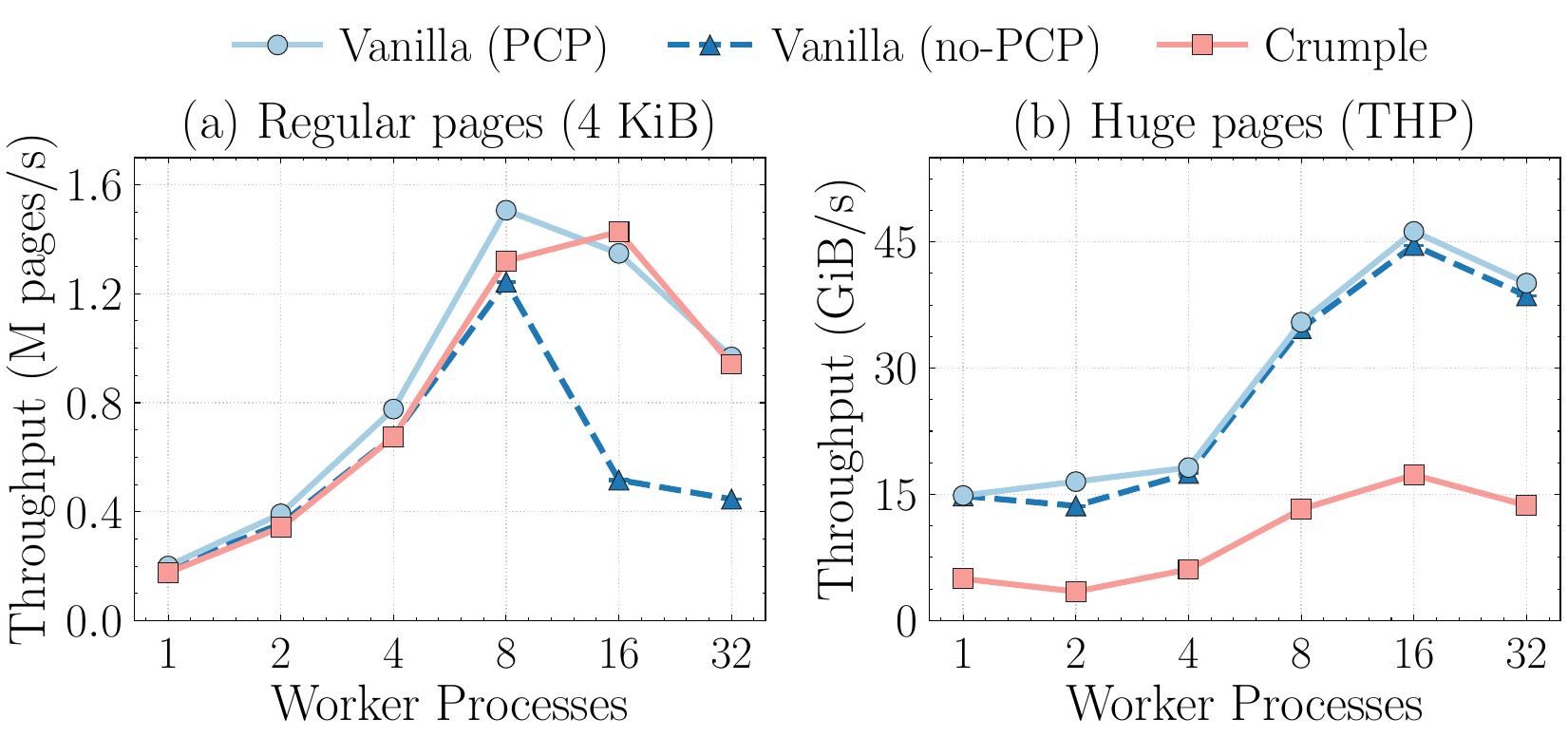}
    \caption{Bare-metal userspace \texttt{mmap}/fault/\texttt{munmap} throughput across worker processes on a 20-core (40-thread) server (mean and interquartile range over five runs) for (a) 4\,KiB regular pages and (b) THP (8\,MiB requests).}
    \label{app_fig:alloc-throughput}
\end{figure}

To maximize multicore allocation throughput, each base-page bin uses its own spinlock to protect its $M$-slot bitmap ($M = 127$) and load count while hashing distributes concurrent faults across thousands of bins.
For huge-page coordination across $N = 2048$ bins, each Huge-Bin maintains a spinlock and an atomic $[0, N]$ occupancy counter per row (the per-row metadata in \S\ref{subsec:OS_pool}), claiming the counter before setting bitmaps and releasing it after clearing them:
\begin{itemize}
    \item \textbf{Base-page allocation:} Locks the two candidate base-page bins in ascending ID order to pick the less-loaded bin, increments a free slot's row counter from $k < N$ to $k + 1$ via compare-and-swap, and sets its bitmap bit.
    \item \textbf{Huge-page allocation:} Locks the two candidate Huge-Bins in ascending ID order, claims an empty row via a $0$-to-$N$ compare-and-swap, and locks each of the $N$ base-page bins individually to set their bitmaps.
    Because base-page paths never take Huge-Bin locks, lock nesting strictly follows Huge-Bin to base-page bin, preventing deadlock.
    \item \textbf{Release:} Clears the slot bitmaps under the base-page bin locks before decrementing the row counter (or resetting $N$ to $0$), ensuring a row is not reused before cleanup completes.
\end{itemize}

To measure \PaperSystem's allocation throughput, we run a multi-process userspace benchmark on a bare-metal server with 20 Intel Xeon E5-2660 v3 physical cores at 2.6\,GHz (40 SMT threads) and 160\,GiB of DDR4-2133 memory.
Because commodity x86 MMUs cannot walk 16-bit \TinyPTEs, this kernel configuration backs standard host x86 page tables with our strided \TP pool allocator (reserving and initializing an entire 8\,MiB strided row across four 2\,MiB x86 PMDs on each THP request), isolating physical pool locking, metadata updates, and page zeroing.
Across 1 to 32 independent worker processes (5 runs per point, avoiding single-process \texttt{mmap\_lock} serialization), each worker repeatedly maps, faults by writing, and unmaps anonymous 4\,KiB pages or 8\,MiB THP regions (\texttt{MADV\_HUGEPAGE}) under \PaperSystem, default Vanilla Linux with per-CPU pagesets (\texttt{Vanilla (PCP)}), and Vanilla with per-CPU pagesets disabled (\texttt{Vanilla (no-PCP)}).
For 4\,KiB pages (Figure~\ref{app_fig:alloc-throughput}a), \texttt{Vanilla (no-PCP)} drops to \VanillaNoPCPAllocFourKAtPeakMPages{} pages/s at \TPAllocFourKPeakWorkers{} processes under buddy zone-lock contention, whereas \PaperSystem stays within \TPAllocFourKOneWorkerOverheadPCP{} of \texttt{Vanilla (PCP)} at 1 process and scales \TPAllocFourKScalingPeak{} to \TPAllocFourKPeakMPages{} pages/s at \TPAllocFourKPeakWorkers{} processes, matching \texttt{Vanilla (PCP)} at 16--32 processes (\TPAllocFourKAtPeakRatioPCP{} and \TPAllocFourKAtThirtyTwoRatioPCP) without per-CPU freelists (before both taper at 32 processes under SMT contention beyond 20 physical cores).
For THP (Figure~\ref{app_fig:alloc-throughput}b), \PaperSystem scales \TPAllocTHPScalingPeak{} from \TPAllocTHPOneWorkerGiBs{} to \TPAllocTHPPeakGiBs{} at \TPAllocTHPPeakWorkers{} processes with zero fallbacks, trailing \texttt{Vanilla (PCP)} (\VanillaPCPAllocTHPAtPeakGiBs) by \VanillaPCPOverTPAllocTHPAtPeakRatio{} due to updating all $N = 2048$ base-bin bitmaps and pool zeroing.
Overall, fine-grained bin locking allows \PaperSystem to scale across cores without per-CPU freelists, matching default Linux on regular-page faults while keeping one-time THP fault overhead bounded.

\subsection{Hardware Synthesis and Decoder Latency Sensitivity}
\label{app_subsec:decode-sensitivity}

Our hardware evaluation (\S\ref{subsec:hardware-evaluation}) uses the GT2N 2-nm w31 ELVT standard-cell library at the typical process corner (0.7\,V, 25\,°C) and sweeps the target clock period for both stages to trace the area-delay curves in Figure~\ref{fig:fork-hardware}(b).
Timing estimates include output-register setup time and use an ideal clock with an analytical wire resistance and capacitance model applied to the routed layout.
To assess sensitivity to the resulting \TPPostcomputeFastestSlack{} one-cycle timing margin, Table~\ref{app_tab:decode-sensitivity} compares geometric-mean page-walk and execution speedups when post-PTE decoding takes two cycles rather than one cycle for every accessed page-table entry (including Unified \PWC{} hits).
Across all evaluated suites, charging a second decode cycle per accessed level has minimal impact on end-to-end execution speedup.

\begin{table}[!htbp]
    \centering
    \caption{Geometric-Mean Speedup Under 1-Cycle vs.\ 2-Cycle Post-PTE Decode}
    \label{app_tab:decode-sensitivity}
    \small
    \begin{tabular}{@{}lcccc@{}}
        \toprule
        & \multicolumn{2}{c}{\textbf{Walk Speedup}} & \multicolumn{2}{c}{\textbf{Exec.\ Speedup}} \\
        \cmidrule(lr){2-3} \cmidrule(l){4-5}
        \textbf{Suite} & \textbf{1-cyc} & \textbf{2-cyc} & \textbf{1-cyc} & \textbf{2-cyc} \\
        \midrule
        Single-process (4\,KiB) & \TPWalkSpeedupGeoMean & \TPTwoCycleWalkSpeedupGeoMean & \TPExecutionSpeedupGeoMean & \TPTwoCycleExecutionSpeedupGeoMean \\
        Multi-process (4\,KiB) & \TPWalkSpeedupLinuxGeoMean & \TPTwoCycleWalkSpeedupLinuxGeoMean & \TPExecutionSpeedupLinuxGeoMean & \TPTwoCycleExecutionSpeedupLinuxGeoMean \\
        THP (\PaperSystem) & \TPTHPWalkSpeedupGeoMean & \TPTwoCycleTHPWalkSpeedupGeoMean & \TPTHPExecutionSpeedupGeoMean & \TPTwoCycleTHPExecutionSpeedupGeoMean \\
        THP (\TPTwoMB) & \TPTwoMBTHPWalkSpeedupGeoMean & \TPTwoMBTwoCycleTHPWalkSpeedupGeoMean & \TPTwoMBTHPExecutionSpeedupGeoMean & \TPTwoMBTwoCycleTHPExecutionSpeedupGeoMean \\
        \bottomrule
    \end{tabular}
\end{table}

\end{document}